\documentclass[12pt,a4paper,aps,prd,tightenlines,
nofootinbib,superscriptaddress]{revtex4-2}

\usepackage[font=small,labelfont=bf]{caption}
\usepackage{subcaption}
\usepackage{graphicx} 
\usepackage{epstopdf}
\usepackage{bm}
\usepackage[colorlinks=true,linktocpage=true,linkcolor=blue,citecolor=blue,urlcolor=blue]{hyperref}
\usepackage{textcomp}
\usepackage{color}
\usepackage{xcolor}
\usepackage{tabularx}
\usepackage{tabu}
\usepackage{amsmath,amssymb,mathtools}
\usepackage[normalem]{ulem}
\renewcommand{\arraystretch}{1.3}
\usepackage{bbold}
\usepackage{tikz}
\usepackage{tikz-feynman}
\usepackage{contour}
\usepackage{adjustbox}
\usepackage{cancel}
\usepackage{slashed}
\usepackage{hyperref}

\definecolor{orcidgreen}{HTML}{A6CE39}

\DeclareRobustCommand{\myorcid}[1]{%
	\texorpdfstring{%
		\href{https://orcid.org/#1}{%
			\tikz[baseline=-0.6ex]{%
				\node[circle,fill=orcidgreen,text=white,
				inner sep=0pt,minimum size=1.8ex,
				font=\sffamily\bfseries\tiny]{iD};
			}%
		}%
	}{}%
}

\makeatletter
\newcommand{\hideappendixsubsections}{%
    \let\l@subsection\@gobbletwo}
\makeatother

\def \MET{\rm E{\!\!\!/}_T}

\def\ICCUB{
    Institut de Ci\`encies del Cosmos (ICCUB),
    Departament de F\'isica Qu\`antica i Astrof\'isica,
    Universitat de Barcelona,
    Mart\'i i Franqu\`es 1, 08028 Barcelona, Spain}

\def\MON{
    School of Physics and Astronomy, Monash University,
    Wellington Road, Clayton, Victoria 3800, Australia}

\begin{document}

\title{Probing coannihilating scalar dark matter with semi-visible Higgs decays}

\author{Arnab Roy\,\myorcid{0000-0003-0249-1440}}
\email{arnab.roy@icc.ub.edu}
\affiliation{\ICCUB}
\affiliation{\MON}

\author{German Valencia\,\myorcid{0000-0001-6600-1290}}
\email{german.valencia@monash.edu}
\affiliation{\MON}

\begin{abstract}
\noindent
We study semi-visible Higgs decays, $H\to\ell^+\ell^-+\cancel{E}_T$, as a probe of a dark sector with two complex scalars in which the heavier state decays into the lighter, stable one and a pair of leptons. Working in an effective field theory with operators up to dimension six and a $\mathbb{Z}_2$ symmetry, the decay rate is controlled by the off-diagonal Higgs portal coupling $C_{H12}$, while the operator mediating the transition between the two scalars, either a contact interaction with leptons or an effective photon coupling, determines the kinematics. Using $pp\to ZH$ with $Z\to jj$ and a boosted-decision-tree analysis, we find that the HL-LHC with $3~{\rm ab}^{-1}$ can probe $C_{H12}\simeq(1$--$2)\times10^{-3}$ at the $3\sigma$ level, beyond current limits on exotic Higgs decays. Interpreting the lighter scalar as thermal dark matter, coannihilation through the Higgs portal alone is accessible only in a narrow region near the Higgs resonance, where direct and indirect detection signals are suppressed. When the relic abundance is instead set by a muon contact interaction, the HL-LHC can test a much wider region, $m_{\phi_1}\simeq34$--55~GeV for $m_{\phi_2}=45$--60~GeV, consistent with perturbative unitarity.
\end{abstract}

\maketitle

\clearpage

\begingroup
\small
\setlength{\parskip}{0pt}
\hypersetup{linkcolor=black}

\makeatletter
\renewcommand{\l@subsubsection}[2]{}
\makeatother

\tableofcontents
\endgroup

\clearpage

\section{Introduction}

Semi-visible Higgs decays into a pair of leptons or two jets plus missing transverse energy ($\MET$) provide a window into the production of new invisible particles that complements other channels~\cite{Aguilar-Saavedra:2022xrb}. We have recently discussed these processes assuming that
the $\MET$ originates from a particle-antiparticle pair
of new light scalars \cite{Dawson:2025dmi}, finding that
their rich kinematic structure allows us to probe
semi-visible Higgs decay rates below the corresponding
SM rates. However, we also found that these bounds were not competitive
with direct or indirect detection constraints when the new
scalars were identified with thermal dark matter candidates.
Beyond the single-scalar scenario considered there,
semi-visible Higgs decays have been proposed as a smoking-gun
signature of a three-Higgs-doublet model (3HDM) featuring
a neutral scalar dark matter candidate and a nearly degenerate
coannihilation partner \cite{Dey:2023exa}.

One of the simplest scenarios for thermal dark matter is the scalar Higgs portal~\cite{Cline:2013gha}, where the same interaction responsible for the annihilation of dark matter in the early universe also induces elastic scattering with nucleons. This scenario is strongly constrained by direct
detection experiments~\cite{LZ:2024zvo}, particularly in the
mass range accessible through Higgs decays. Coannihilation
offers a way around this tension, since off-diagonal
interactions can determine the relic abundance while allowing
the diagonal couplings subject to direct and indirect
detection constraints to remain small~\cite{Casas:2017jjg}. The heavier scalar can be produced together with the lighter
one in Higgs decays and subsequently decay into the lighter
scalar and a pair of SM fermions, providing an opportunity
to probe such scenarios through semi-visible Higgs decays.

The collider phenomenology of inelastic scalar dark matter has also been explored in the context of long-lived coannihilation partners and displaced signatures~\cite{Guo:2021vpb,Guo:2025qes}. More recently, the sensitivity of the LHC to soft dilepton
signatures in extended scalar dark matter models has been
investigated in Ref.~\cite{Belyaev:2026umj}. In the present work, we adopt an effective field theory (EFT) approach to investigate semi-visible Higgs decays without restricting ourselves to a particular ultraviolet completion. This allows us to explore different interactions governing the transition between the two dark scalars and study their impact on collider phenomenology. In particular, we investigate whether the parameter space
favoured by thermal dark matter can be probed at the
HL-LHC through semi-visible Higgs decays while satisfying
existing constraints on exotic Higgs decays.

We carry out this study within a $\phi$SMEFT framework
with two new complex scalar singlets, $\phi_1$ and $\phi_2$,
and operators up to dimension six. We impose a discrete
$\mathbb{Z}_2$ symmetry under which the new scalars are
odd, and the SM particles are even, rendering the lighter
scalar $\phi_1$ stable. Alternatively, the stability of $\phi_1$ can be ensured
by assigning a common conserved dark charge to the two scalars.
We consider two mechanisms for the transition from the
heavier to the lighter scalar, namely a contact interaction
with SM fermions and a photon-mediated interaction.
For the collider analysis, we focus on associated Higgs
production, $pp\to ZH$, with $Z\to jj$ and
$H\to\ell^+\ell^-+\MET$, where $\ell=e,\mu$.
Although gluon fusion and vector boson fusion offer larger
Higgs production cross sections, the associated $ZH$
production channel provides an additional handle for
signal identification through the reconstruction of the
$Z$ boson
\cite{ATLAS:2018nda,Aguilar-Saavedra:2022xrb,Dawson:2025dmi}.

The EFT operators are introduced in Sec.~\ref{sec:framework}.
We discuss the constraints from Higgs decays,
along with the decay properties of the heavier scalar, in
Sec.~\ref{sec:higgsdecay}.
The dark matter relic abundance and direct and indirect
detection constraints are discussed in Sec.~\ref{sec:darkmatter}.
Our collider analysis is described in Sec.~\ref{sec:analysis},
with the results presented in Sec.~\ref{sec:results}.
We summarize our findings in Sec.~\ref{sec:conclusions}.
The constraints on $Z$-current operators, photon-mediated
amplitudes and parton-level dilepton spectra are presented
in Appendices~\ref{app:zcurrent}, \ref{app:photon} and \ref{app:spectra}, respectively.

\section{EFT framework}
\label{sec:framework}

We consider scenarios in which the SM is extended by
two complex scalar singlets interacting with SM particles
through $SU(3)_c\times SU(2)_L\times U(1)_Y$
gauge-invariant operators up to dimension six. Such operators have been
catalogued within the more general framework of DSMEFT
in the literature~\cite{Criado:2021trs,Aebischer:2022wnl,Harnik:2008uu,Goodman:2010yf,Goodman:2010qn,Beltran:2010ww,Goodman:2010ku,Kamenik:2011vy,Fox:2011pm,DelNobile:2011uf,Cheung:2012gi,Buckley:2013jwa,Bell:2013wua,DeSimone:2013gj,Fedderke:2014wda,Matsumoto:2014rxa,Crivellin:2014qxa,Crivellin:2014gpa,Duch:2014xda,Hisano:2015bma,Crivellin:2015wva,Matsumoto:2016hbs,DeSimone:2016fbz,Bishara:2016hek,Bauer:2016pug,Bruggisser:2016nzw,Pobbe:2017wrj,Belwal:2017nkw,Han:2017qkr,Brod:2017bsw,Belyaev:2018pqr,Arina:2020mxo,Barman:2020plp,Barman:2020ifq,Bhattacharya:2021edh,GAMBIT:2021rlp,Barducci:2021egn,He:2022ljo,Borah:2024twm,Roy:2024ear,Roy:2025pht,Borah:2025ema}. Restricting the new degrees of freedom to gauge-singlet
scalars defines a subset of DSMEFT, which we refer to as
$\phi$SMEFT, following Ref.~\cite{Roy:2025pht}. However, in contrast to the single real scalar considered in Ref.~\cite{Roy:2025pht},
we introduce two complex scalars to accommodate
coannihilation.  The imposed $\mathbb{Z}_2$ symmetry requires the new
scalars to be produced in pairs in the processes considered
here. We assume $m_{\phi_2}>m_{\phi_1}$, so that the
heavier scalar $\phi_2$ can decay into the lighter one,
$\phi_1$, which is stable.

The $\phi$SMEFT Lagrangian contains operators of dimension
four and six,
\begin{align}
\mathcal{L}_{\phi\mathrm{SMEFT}}
&=\mathcal{L}_{\mathrm{SM}}+\mathcal{L}_{\mathrm{dark}}
+\sum_i C_i^{(4)}\mathcal{O}_i^{(4)}
+\frac{1}{\Lambda^2}\sum_i C_i^{(6)}\mathcal{O}_i^{(6)},
\label{eq:phismeft}
\end{align}
where $\mathcal{L}_{\mathrm{SM}}$ is the SM Lagrangian,
$\mathcal{L}_{\mathrm{dark}}$ contains terms involving
only the dark scalars, and $\Lambda$ is the scale of
new physics suppressing the dimension-six operators. The coefficient functions $C_\alpha$ are taken to be real without any loss of generality because we only discuss CP-even observables. Since all the operators lead to BSM particles in the external state for the processes we study, 
there is no interference with the SM. This results in observables being proportional to $|C_\alpha/\Lambda^2|^2$. As in \cite{Dawson:2025dmi}, we do not include pure dimension-6 SMEFT operators constructed solely from SM fields as they contribute to Higgs semi-visible decay at higher order. We select only the subset of operators relevant to our study, from the following categories. To keep the notation compact, we omit the common factor
$1/\Lambda^2$ from the dimension-six interaction terms
below, so that all Wilson coefficients $C_i$ are
dimensionless. Furthermore, we use $H$ to denote the SM
Higgs doublet when writing gauge-invariant operators and
the physical Higgs boson when discussing processes after
electroweak symmetry breaking.

\begin{itemize}
    \item The scalar-singlet DM Higgs portal includes the operators
    \begin{align}
    {\cal L}=C_{H11}(H^\dagger H)\phi_1^\dagger\phi_1+C_{H22}(H^\dagger H)\phi_2^\dagger\phi_2+C_{H12}(H^\dagger H-\frac{v^2}{2})(\phi_1^\dagger\phi_2+\phi_2^\dagger\phi_1),
    \label{eq:lhportal}
\end{align}
where we have omitted the free DM scalar Lagrangians as well as any self-interactions as they do not enter our discussion except through the masses $m_{\phi_{1,2}}$. The first two terms contribute to the new scalar masses, which may also arise from other sources. The first term contributes to invisible Higgs decay, and as such its coefficient is severely constrained. The second term contributes to semi-visible Higgs decay with at least four fermions in the final state. The relevant portal coupling for our study of semi-visible Higgs decay is then the one in the last term $C_{H12}$.
    \item Lepton scalar couplings
\begin{align}
     {\mathcal L}  &= C^{ij}_{e\phi 11}(\overline l_i e_j H) \phi_1^\dagger\phi_1 + C^{ij}_{e\phi 22}(\overline l_i e_j H) \phi_2^\dagger\phi_2 \nonumber \\ 
     &+ C^{ij}_{e\phi 12}(\overline l_i e_j H) \phi_1^\dagger\phi_2  + C^{ij}_{e\phi 21}(\overline l_i e_j H) \phi_2^\dagger\phi_1 + h.c. 
     \label{eq:llyukawa}
\end{align}   
The first operator in Eq.~\ref{eq:llyukawa} is identical
to that studied in Ref.~\cite{Dawson:2025dmi}, where it
was found that semi-visible Higgs decays can probe
$|C_{e\phi11}|/\Lambda^2\sim(40$--$100)~\mathrm{TeV}^{-2}$
at the $3\sigma$ level at the HL-LHC for
$m_{\phi_1}\lesssim40$~GeV, considering the first two
lepton generations (see Figure~9d of \cite{Dawson:2025dmi}). 
The second operator, ${\cal O}_{e\phi 22}$, contributes to semi-visible Higgs decay with at least six fermions in the final state and will not be considered in our collider analysis.

The mixed couplings in the second line mediate the decay
$\phi_2\to\phi_1\ell_i^-\ell_j^+$ and, in combination
with ${\cal O}_{H12}$, contribute to semi-visible Higgs
decay with two charged leptons in the final state. These operators also allow the direct four-body Higgs
decay $H\to\phi_1\phi_2^\dagger\ell_i^-\ell_j^+$
and its charge-conjugate process, independently of the
Higgs portal coupling.

\item Quark scalar-like couplings
\begin{align}
{\cal L}
&= C^{ij}_{u\phi11}(\overline q_i u_j\widetilde H)
\phi_1^\dagger\phi_1
+ C^{ij}_{u\phi22}(\overline q_i u_j\widetilde H)
\phi_2^\dagger\phi_2 \nonumber\\
&+ C^{ij}_{u\phi12}(\overline q_i u_j\widetilde H)
\phi_1^\dagger\phi_2
+ C^{ij}_{u\phi21}(\overline q_i u_j\widetilde H)
\phi_2^\dagger\phi_1 + h.c. \nonumber\\
&+ C^{ij}_{d\phi11}(\overline q_i d_j H)
\phi_1^\dagger\phi_1
+ C^{ij}_{d\phi22}(\overline q_i d_j H)
\phi_2^\dagger\phi_2 \nonumber\\
&+ C^{ij}_{d\phi12}(\overline q_i d_j H)
\phi_1^\dagger\phi_2
+ C^{ij}_{d\phi21}(\overline q_i d_j H)
\phi_2^\dagger\phi_1 + h.c.
\label{eq:qqyukawa}
\end{align}
where $\widetilde H=i\sigma_2 H^*$.
These terms follow the same pattern as those in
Eq.~\ref{eq:llyukawa}, with only the ones containing both
$\phi_1$ and $\phi_2$ mediating the decay
$\phi_2\to\phi_1 q_i\bar q_j$, leading to semi-visible Higgs
decay into jets and $\MET$. We do not consider this
hadronic Higgs decay channel in our collider analysis.
\item Fermion vector couplings
\begin{align}
   {\cal L}=& i\left(C_{\phi\phi\ell} (\phi_1^\dagger \overleftrightarrow{\partial_\mu}\phi_2)\bar l \gamma^\mu l + C_{\phi\phi q} (\phi_1^\dagger \overleftrightarrow{\partial_\mu}\phi_2)\bar q \gamma^\mu q+C_{\phi\phi e} (\phi_1^\dagger \overleftrightarrow{\partial_\mu}\phi_2)\bar e \gamma^\mu e \right. \nonumber \\ +&\left. C_{\phi\phi d} (\phi_1^\dagger \overleftrightarrow{\partial_\mu}\phi_2)\bar d\gamma^\mu d + C_{\phi\phi u} (\phi_1^\dagger \overleftrightarrow{\partial_\mu}\phi_2)\bar u\gamma^\mu u \right)+h.c.
   \label{eq:currents}
\end{align}
We suppress the SM flavor indices for simplicity.
These terms can also mediate the decay
$\phi_2\to\phi_1\bar f f$.
  \item Higgs and new scalars with a $Z$ portal
\begin{align}
{\cal L}
&=(H^\dagger\overleftrightarrow{D}^\mu H)
\Big[
C_{DH11}(\phi_1^\dagger
\overleftrightarrow{\partial_\mu}\phi_1)
+C_{DH22}(\phi_2^\dagger
\overleftrightarrow{\partial_\mu}\phi_2)
+C_{DH12}\left(
\phi_1^\dagger\overleftrightarrow{\partial_\mu}\phi_2
+\phi_2^\dagger\overleftrightarrow{\partial_\mu}\phi_1
\right)
\Big],
\label{eq:hdhfac}
\end{align}
where the double arrow notation has the usual meaning, e.g., $(\phi^\dagger \overleftrightarrow{\partial_\mu}\phi)\equiv (\phi^\dagger \overrightarrow{\partial_\mu}\phi)-(\phi^\dagger \overleftarrow{\partial_\mu}\phi)$. These operators contribute to invisible and semi-visible
$Z$ decays, which provide strong constraints on their
coefficients. The corresponding decay rates and constraints
are discussed in Appendix~\ref{app:zcurrent}.

    \item Terms with field strength tensors
\begin{align}
\label{eq:tensors1}
     {\cal L} =&g^\prime C_{\phi\phi B}\left(\partial_\mu \phi_1^\dagger \partial_\nu \phi_2\right)B^{\mu\nu}+{\rm h.c.}
\end{align}
As the scalars are weak singlets, there is only one operator of this type. This operator is redundant, as it can be eliminated using the equations of motion. It is nevertheless useful to discuss the photon coupling it induces after electroweak symmetry breaking, 
\begin{align}
\label{eq:emver}
{\cal L}_{\phi\phi A} =e C_{\phi\phi A}\left(\partial_\mu \phi_1^\dagger \partial_\nu \phi_2\right)F^{\mu\nu}+{\rm h.c.},
\end{align}
where $e C_{\phi\phi A}=g^\prime c_W C_{\phi\phi B}$.
Integrating by parts and using the electromagnetic
equation of motion, this interaction can be expressed
in terms of fermion vector currents of the same
Lorentz structure as those in Eq.~\ref{eq:currents},
\begin{align}
 {\cal L}_{\phi\phi A}   &=
     -e C_{\phi\phi A}(\partial_\mu F^{\mu\nu})\phi_1^\dagger\partial_\nu \phi_2 +{\rm h.c.}
     = -\frac{e^2}{2} C_{\phi\phi A} (\phi_1^\dagger \overleftrightarrow{\partial_\mu}\phi_2)\sum_f Q_f \bar f \gamma^\mu f+{\rm h.c.}.
\end{align}
When written in the form of Eq.~\ref{eq:emver}, this operator underlies the study of \cite{Dey:2023exa}, where a photon is assumed to mediate the transition $\phi_2\to\phi_1 \bar f f$. The coefficient $C_{\phi\phi A}$ in that study is generated by charged particles in the 3HDM entering at one loop \cite{Cordero:2017owj}. We will keep this effective photon coupling in our study for comparison purposes. A corresponding contribution  mediated by a $Z$ boson is undetectably small as it is suppressed by $q^2/m_Z^2\lesssim((m_{\phi_2}- m_{\phi_1})/m_Z)^2$. \footnote{Using the hypercharge equation of motion in
Eq.~\ref{eq:tensors1} also produces a contribution to the interaction between the off-diagonal dark-scalar current and the
Higgs current ${\cal O}_{DH12}$.}

\end{itemize}

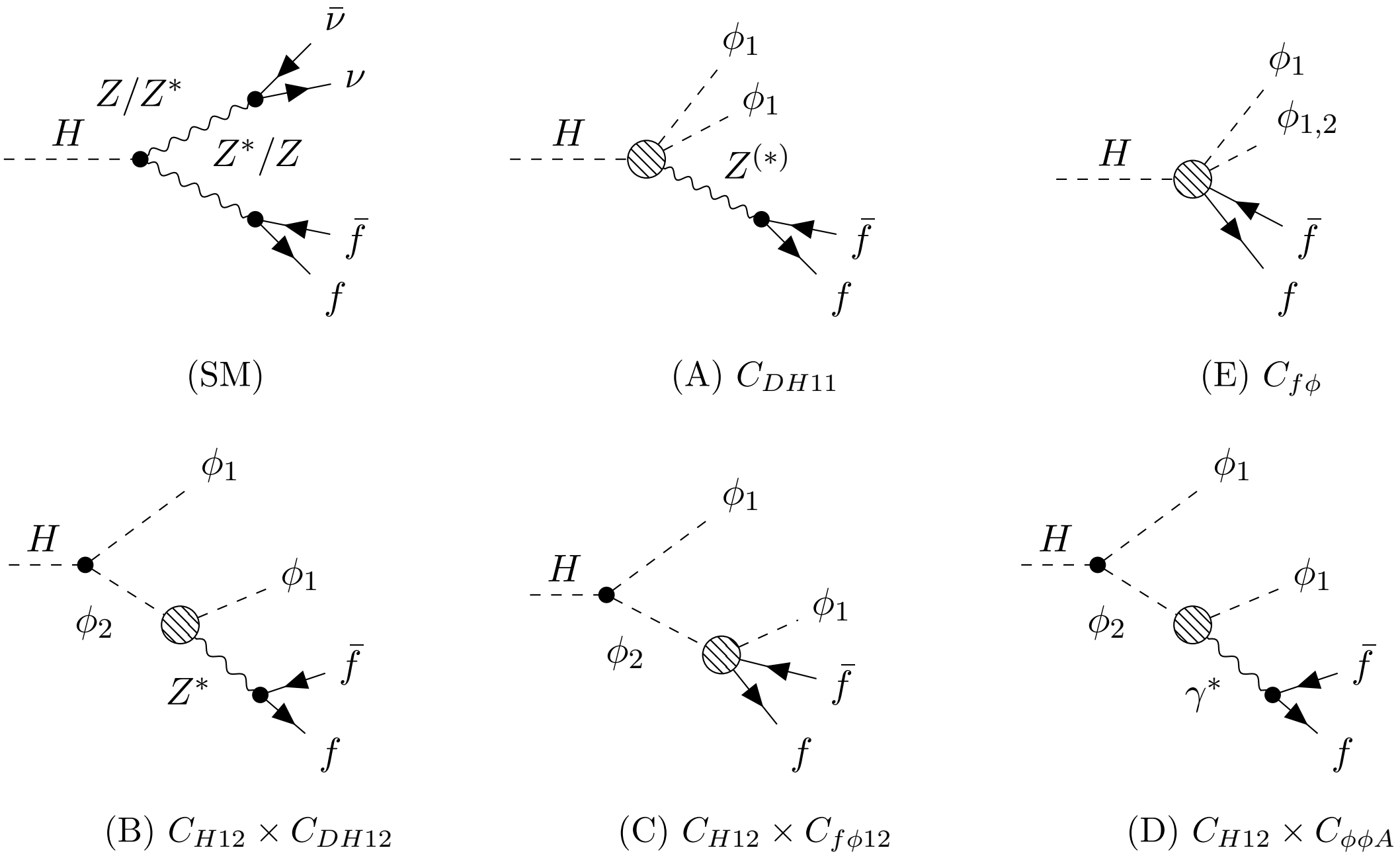
\begin{figure}
	\centering
	% ---------------- (SM) ----------------
	\begin{subfigure}[b]{0.3\textwidth}
		\centering
		\begin{tikzpicture}
			\begin{feynman}
				\vertex [dot](c) at ( 1.9, 0.6) {};
				\vertex [dot](d) at ( 1.9, -0.6) {};
				\vertex (c1) at ( 2.7, 1.4) {$\bar{\nu}$};
				\vertex (c2) at ( 2.9, 0.8) {$\nu$};
				\vertex (d1) at ( 2.9, -0.8) {$\bar{f}$};
				\vertex (d2) at ( 2.7, -1.4) {$f$};
				\vertex[] (e) at (-0.75, 0){};
				\vertex[dot] (f) at ( 0.75, 0) {\contour{white}{}};
				\diagram* {
					(f) -- [photon,edge label=$\small{Z/Z^*}$] (c),
					(f) -- [photon, edge label=$\small{Z^{*}/Z}$] (d),
					(e) -- [scalar, edge label=$H$] (f),
					(c1) -- [fermion] (c),
					(c) -- [fermion] (c2),
					(d1) -- [fermion] (d),
					(d) -- [fermion] (d2)
				};
			\end{feynman}
		\end{tikzpicture}
		\caption*{~~~~~~~~(SM)}
	\end{subfigure}
	% ---------------- (A): O_DH11, H -> phi1 phi1 Z* ----------------
	\begin{subfigure}[b]{0.3\textwidth}
		\centering
		\begin{tikzpicture}
			\begin{feynman}
				\vertex [dot](d) at ( 1.9, -0.6) {};
				\vertex (c1) at ( 1.7, 1.2) {$\phi_1$};
				\vertex (c2) at ( 1.9, 0.6) {$\phi_1$};
				\vertex (d1) at ( 2.9, -0.8) {$\bar{f}$};
				\vertex (d2) at ( 2.7, -1.4) {$f$};
				\vertex[] (e) at (-0.75, 0){};
				\vertex[blob,scale=0.5] (f) at ( 0.75, 0) {\contour{white}{}};
				\diagram* {
					(f) -- [photon, edge label=$Z^{(*)}$] (d),
					(e) -- [scalar, edge label=$H$] (f),
					(f) -- [scalar] (c1),
					(f) -- [scalar] (c2),
					(d1) -- [fermion] (d),
					(d) -- [fermion] (d2)
				};
			\end{feynman}
		\end{tikzpicture}
		\caption*{~~~~~~~~~~~~(A)~$C_{DH11}$}
	\end{subfigure}
	% ---------------- (E): contact operator with the Higgs leg, H -> phi1 phi_{1,2} f fbar ----------------
	\begin{subfigure}[b]{0.3\textwidth}
		\centering
		\begin{tikzpicture}
			\begin{feynman}
				\vertex (c1) at ( 1.7, 1.2) {$\phi_1$};
				\vertex (c2) at ( 1.9, 0.6) {$\phi_{1,2}$};
				\vertex (d1) at ( 1.9, -0.6) {$\bar{f}$};
				\vertex (d2) at ( 1.7, -1.2) {$f$};
				\vertex[] (e) at (-0.75, 0){};
				\vertex[blob, scale=0.5] (f) at ( 0.75, 0) {\contour{white}{}};
				\diagram* {
					(d1) -- [fermion] (f),
					(f) -- [scalar] (c1),
					(f) -- [scalar] (c2),
					(f) -- [fermion] (d2),
					(e) -- [scalar, edge label=$H$] (f)
				};
			\end{feynman}
		\end{tikzpicture}
		\caption*{~~~~~~~~~~~~(E)~$C_{f\phi}$}
	\end{subfigure}

	\vspace{0.6em}
	% ---------------- (B): C_H12 then O_DH12, phi2 -> phi1 Z* -> phi1 f fbar ----------------
	\begin{subfigure}[b]{0.3\textwidth}
		\centering
		\begin{tikzpicture}
			\begin{feynman}
				\vertex[] (e) at (-0.15, 0){};
				\vertex[dot] (f) at ( 0.75, 0) {};
				\vertex (c1) at ( 2.1, 1.0) {$\phi_1$};
				\vertex[blob,scale=0.5] (d) at ( 1.7, -0.6) {\contour{white}{}};
				\vertex (c2) at ( 2.9, -0.1) {$\phi_1$};
				\vertex[dot] (g) at ( 2.5, -1.3) {};
				\vertex (d1) at ( 3.4, -1.0) {$\bar{f}$};
				\vertex (d2) at ( 3.2, -1.9) {$f$};
				\diagram* {
					(e) -- [scalar, edge label=$H$] (f),
					(f) -- [scalar] (c1),
					(f) -- [scalar, edge label'=$\phi_2$] (d),
					(d) -- [scalar] (c2),
					(d) -- [photon, edge label'=$Z^*$] (g),
					(d1) -- [fermion] (g),
					(g) -- [fermion] (d2)
				};
			\end{feynman}
		\end{tikzpicture}
		\caption*{~~~~~~~~~~~~(B)~$C_{H12}\times C_{DH12}$}
	\end{subfigure}
	% ---------------- (C): C_H12 then contact, phi2 -> phi1 f fbar ----------------
	\begin{subfigure}[b]{0.3\textwidth}
		\centering
		\begin{tikzpicture}
			\begin{feynman}
				\vertex[] (e) at (-0.15, 0){};
				\vertex[dot] (f) at ( 0.75, 0) {};
				\vertex (c1) at ( 2.1, 1.0) {$\phi_1$};
				\vertex[blob,scale=0.5] (d) at ( 1.9, -0.6) {\contour{white}{}};
				\vertex (c2) at ( 3.0, -0.1) {$\phi_1$};
				\vertex (d1) at ( 3.1, -0.9) {$\bar{f}$};
				\vertex (d2) at ( 2.7, -1.6) {$f$};
				\diagram* {
					(e) -- [scalar, edge label=$H$] (f),
					(f) -- [scalar] (c1),
					(f) -- [scalar, edge label'=$\phi_2$] (d),
					(d) -- [scalar] (c2),
					(d1) -- [fermion] (d),
					(d) -- [fermion] (d2)
				};
			\end{feynman}
		\end{tikzpicture}
		\caption*{~~~~~~~~~~~~(C)~$C_{H12}\times C_{f\phi 12}$}
	\end{subfigure}
	% ---------------- (D): C_H12 then photon operator, phi2 -> phi1 gamma* -> phi1 f fbar ----------------
	\begin{subfigure}[b]{0.3\textwidth}
		\centering
		\begin{tikzpicture}
			\begin{feynman}
				\vertex[] (e) at (-0.15, 0){};
				\vertex[dot] (f) at ( 0.75, 0) {};
				\vertex (c1) at ( 2.1, 1.0) {$\phi_1$};
				\vertex[blob,scale=0.5] (d) at ( 1.7, -0.6) {\contour{white}{}};
				\vertex (c2) at ( 2.9, -0.1) {$\phi_1$};
				\vertex[dot] (g) at ( 2.5, -1.3) {};
				\vertex (d1) at ( 3.4, -1.0) {$\bar{f}$};
				\vertex (d2) at ( 3.2, -1.9) {$f$};
				\diagram* {
					(e) -- [scalar, edge label=$H$] (f),
					(f) -- [scalar] (c1),
					(f) -- [scalar, edge label'=$\phi_2$] (d),
					(d) -- [scalar] (c2),
					(d) -- [photon, edge label'=$\gamma^*$] (g),
					(d1) -- [fermion] (g),
					(g) -- [fermion] (d2)
				};
			\end{feynman}
		\end{tikzpicture}
		\caption*{~~~~~~~~~~~~(D)~$C_{H12}\times C_{\phi\phi A}$}
	\end{subfigure}
	\caption{\small Representative Feynman diagrams for semi-visible Higgs decays with two dark scalars $\phi_1$ (invisible) and $\phi_2$. Top: a representative SM process, the direct mode $H\to\phi_1\phi_1^\dagger Z^{(*)}$ induced by $\mathcal{O}_{DH11}$ (A), and the direct mode $H\to\phi_1\phi_{1,2}^\dagger f\bar f$ from the Higgs leg of the scalar contact operators, which requires no Higgs portal coupling (E); a final-state heavier scalar can subsequently decay as in (B)--(D). Bottom: mixed scalar production through the Higgs portal $H\to\phi_1\phi_2^\dagger+\mathrm{h.c.}$, followed by $\phi_2\to\phi_1 f\bar f$ or its charge-conjugate decay via $\mathcal{O}_{DH12}$ and an off-shell $Z$ (B), via the contact operators (C), or via the photon operator with coefficient $C_{\phi\phi A}$ and an off-shell photon (D). Dots denote renormalizable vertices and cross-hatched circles denote insertions of dimension-six operators. Dark-charge labels are suppressed in the diagrams.}
	\label{fig:feynmandiagrams3hdm}
\end{figure}

Throughout Eqs.~\ref{eq:lhportal}-\ref{eq:hdhfac} we use the notation $H$ for the SM Higgs doublet, $l_i, q_i$ for the left-handed lepton and quark doublets, with flavor index $i$, and $e_i,u_i,d_i$ for the right-handed charged lepton, up- and down-quarks with flavor index $i$, respectively. The different operators contribute to semi-visible Higgs decay through diagrams such as those illustrated in Figure~\ref{fig:feynmandiagrams3hdm}.

\section{Constraints from Higgs decay}
\label{sec:higgsdecay}
\subsection{Invisible Higgs width}

It is known that operators involving multiple SM  Higgs bosons and DM fields without any other SM fields or covariant derivatives are strongly constrained by the measurements of Higgs invisible decays \cite{Criado:2021trs} and for this reason we have not listed most of them in Section~\ref{sec:framework}.

Of the operators listed, $O_{H11}$ contributes to the invisible Higgs width as \footnote{This partially explains why the scalar singlet DM Higgs portal {\it without} coannihilation is ruled out \cite{Cline:2013gha} in the region $m_{\phi_1}\lesssim 62$ GeV.},
\begin{align}
    \Gamma(H\to  \phi_1 \phi_1^\dagger) = \frac{|C_{H11}|^2v^2}{16\pi m_H}\left(1-\frac{4m_{\phi_1}^2}{m_H^2}\right)^{1/2}.
\end{align}
With current measurements requiring ${\rm Br}(H\to {\rm invisible})\leq 10.7\%$~\cite{ATLAS:2023tkt} and using the SM Higgs width of 4.1 MeV for normalisation, we then find  $|C_{H11}|\lesssim 6.7\times 10^{-3}$, a limit that we show as a function of $m_{\phi_1}$ on the left panel of Figure~\ref{fig:ch11lim}. 

The operators $O_{DH11}$ and $O_{DH12}$ also contribute
to the invisible Higgs width. For $O_{DH11}$, the constraint
from the invisible $Z$ width is stronger wherever the
corresponding $Z$ decay is kinematically allowed.
The detailed constraints on these operators are presented
in Appendix~\ref{app:zcurrent}.

\subsection{semi-visible Higgs decay} 

semi-visible Higgs decay occurs in our model through the processes $H\to \phi_1\phi_1^\dagger\ell^+\ell^-$ and $H\to \phi_1\phi_1^\dagger jj$, which lead to $H\to \ell^+\ell^- + \MET$ and $H\to  jj+ \MET$ respectively. For conciseness, we concentrate on the leptonic final state for this discussion. The operator  $O_{e\phi 11}$ in Eq.~\ref{eq:llyukawa}, for example, generates this amplitude, as was already studied in \cite{Dawson:2025dmi}. However, indirect detection bounds on $\phi_1$ will constrain this coupling beyond what is observable in semi-visible Higgs decay. For the present coannihilation scenario, we require the lepton pair to originate in the transition $\phi_2\to\phi_1 \ell^+\ell^-$. As such, semi-visible Higgs decay occurs through the chain
\begin{align}
    H\to \phi_1 \phi_2^\dagger + \phi_2 \phi_1^\dagger \to \phi_1\phi_1^\dagger \ell^+\ell^-
    \label{eq:chain}
\end{align}
mediated by both $C_{H12}$ and $C_{e\phi 12}$, $C_{e\phi 21}$. In the narrow-width approximation, the overall strength of the transition interaction cancels from the rate when the corresponding branching ratio is fixed. The rate is then controlled by $C_{H12}$, while the operator responsible for $\phi_2\to\phi_1\ell^+\ell^-$ determines the decay spectrum. Here we use
$\Gamma(H\to\phi_{1,2}\phi^\dagger_{2,1})
\equiv\Gamma(H\to\phi_1\phi^\dagger_2)
+\Gamma(H\to\phi_2\phi^\dagger_1)$.

 In the narrow width approximation, we have
\begin{align}
\Gamma(H\to\phi_1\phi_1^\dagger\bar f f)
&=\Gamma(H\to\phi_{1,2}\phi^\dagger_{2,1})
{\rm Br}(\phi_2\to\phi_1\bar f f).
\label{eqn:narrowwa}
\end{align}
The first factor in Eq.~\ref{eqn:narrowwa} depends on the masses $m_{\phi_{2,1}}$ and sets the overall scale, it is given by
\begin{align}
    \Gamma(H\to \phi_{1,2}\phi^\dagger_{2,1})=\frac{C_{H12}^2 v^2}{8\pi m_H} \lambda^{1/2}(1,m_1^2/m_H^2,m_2^2/m_H^2)
\end{align}
where $\lambda(a,b,c)=a^2+b^2+c^2-2ab-2ac-2bc$.
The second factor in Eq.~\ref{eqn:narrowwa}, the branching ratio, is a function of all the active couplings from Eqs.~\ref{eq:llyukawa},~\ref{eq:qqyukawa},~\ref{eq:hdhfac},~and~\ref{eq:currents} (or equivalently Eq.~\ref{eq:emver}). A preliminary estimate on the bounds that can be obtained on $C_{H12}$ from semi-visible Higgs decay consists of using a branching ratio of one and requiring $\Gamma(H \to \phi^\dagger_{1,2} \phi_{2,1})<\Gamma(H\to {\rm undetected})$.
The current bound on the undetected Higgs width $\sim 25\%$ \cite{CMS:2026zxu} then leads to $C_{H12}\lesssim 7.3\times 10^{-3}$. This will be further refined with our collider analysis. For different masses, $m_{\phi_{1,2}}$, this bound is about 60\% weaker than what is shown with the dashed lines of Figure~\ref{fig:hwidth2}.

\subsection{Scalar decay into visible particles: $\phi_2\to \phi_1 \bar f f$}

The decay $\phi_2\to\phi_1\bar f f$ is responsible for turning a potentially invisible Higgs decay into a semi-visible one. The semi-visible decay rate depends on the branching ratio as in Eq.~\ref{eqn:narrowwa}, but the LHC sensitivity also depends on the kinematic details. We now discuss two possibilities for the decay of $\phi_2$ involving the operators introduced in Section~\ref{sec:framework}.
The $Z$-mediated decay is discussed in Appendix~\ref{app:zcurrent}.

\subsubsection {Photon-mediated transition rate}

We first consider the operator in Eq.~\ref{eq:emver},  relegating a discussion of its connection to electromagnetic form factors to the appendix.  The resulting amplitude for $\phi_2\to\phi_1 \bar f f$ takes the form,
\begin{align}
    {\cal M}\left(\phi_2\to \phi_1\bar f f\right)&=\frac{e^2 Q_f C_{\phi\phi A}}{\Lambda^2}\bar f~\slashed{p}_{\phi_1}~ f. 
\end{align}
From this it follows  in the limit of massless fermions, $m_f\ll m_{\phi_2}-m_{\phi_1}$,  and denoting the ratio of scalar masses by $r_1=m_{\phi_1}/m_{\phi_2}$, that the decay rate into a single fermion is given by 
\begin{align}
     {\Gamma}(\phi_2\to \phi_1\bar f  f)&=\frac{ \left(e^2 Q_fC_{\phi\phi A}\right)^2}{\Lambda^4}\frac{m_{\phi_2}^5}{3072\pi^3}\left(1-8r_1^2+8r_1^6-r_1^8-12r_1^4\log r_1^2\right)
\end{align}
 The mass gap $m_{\phi_2}-m_{\phi_1}$ determines which modes are allowed in the $\phi_2$ decay and thus the branching ratio. Away from kinematic thresholds, and treating the light quarks as free, the branching fraction is simply given by the familiar result
\begin{align*}
    BR(\phi_2\to \phi_1 e^+e^-) &= \frac{1}{\sum_{f }N_c Q_f^2 },
\end{align*}
where the sum runs over all fermions such that $2m_f<m_{\phi_2}-m_{\phi_1}$. We have confirmed numerically using {\tt MadGraph5}~\cite{Alwall:2014hca} for ${\rm Br}(H \to \phi_1 \phi_1^\dagger e^+e^-)$ that the narrow width approximation is excellent in these decays. Our numerical analysis of semi-visible Higgs decay at the LHC will rely entirely on a {\tt MadGraph5} evaluation of the $\phi_2$ width with its corresponding treatment of light quarks.

\subsubsection{Contact term mediated transition rate}

$\phi_2\to\phi_1\bar f f$ can also be mediated by the
contact interactions that follow from
Eqs.~\ref{eq:llyukawa}--\ref{eq:currents}.
For Eqs.~\ref{eq:llyukawa} and \ref{eq:qqyukawa},
in the limit of massless fermions,
$m_f\ll m_{\phi_2}-m_{\phi_1}$, the decay rate is
given by the expression
\begin{align}
    \Gamma(\phi_2\to\phi_1 f_i^-f_j^+)
    &= N_c\frac{v^2}{\Lambda^4}
    \left(|C^{ij}_{f\phi12}|^2+|C^{ji}_{f\phi21}|^2\right)
    \frac{m_{\phi_2}^3}{3072\pi^3}
    \left(1+9r_1^2-9r_1^4-r_1^6
    +6r_1^2(1+r_1^2)\log r_1^2\right).
    \label{eq:phi2decayY}
\end{align}
where $N_c=1$ for $C^{ij}_{e\phi (12,21)}$ and $N_c=3$ for $C^{ij}_{(u,d)\phi (12,21)}$. The branching fraction in this case will depend on the number of these couplings that are non-zero, and on their relative values. For our LHC analysis below, we use
$C^{11}_{e\phi(12,21)}=C^{22}_{e\phi(12,21)}$
for $H\to\ell^+\ell^-+\MET$, with $\ell=e,\mu$
and a combined branching ratio
${\rm Br}(\phi_2\to\phi_1 e^+e^-)
+{\rm Br}(\phi_2\to\phi_1\mu^+\mu^-)=1$,
taking all other operators mediating the decay of
$\phi_2$ to vanish.

\subsubsection{Scalar decay length}

\begin{figure}
	\centering
    \includegraphics[width=0.43\linewidth]{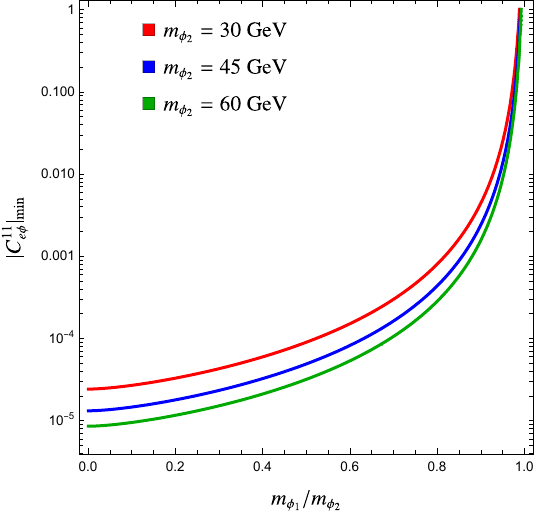}
\includegraphics[width=0.43\linewidth]{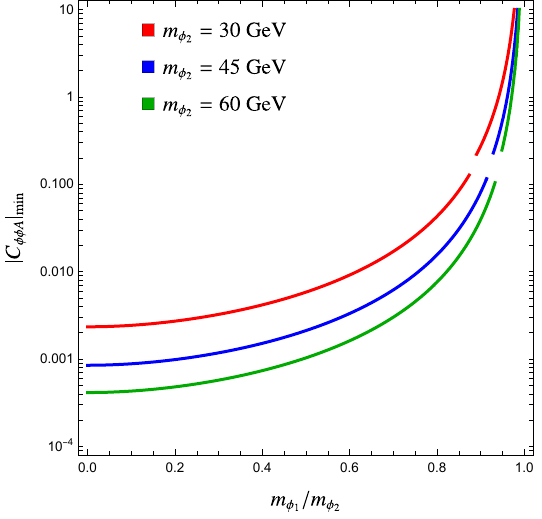}
    \caption{The lines indicate the lower limits on the
couplings below which the $\phi_2$ proper decay length
exceeds 5~m, so that $\phi_2$ may escape the LHC
detectors before decaying.
Left panel:
$C_{\ell\phi}\equiv
C^{11}_{e\phi(12,21)}=C^{22}_{e\phi(12,21)}$;
right panel: $C_{\phi\phi A}$, with only leptonic
final states included, where the apparent
discontinuities are associated with the opening
of the $\tau^+\tau^-$ channel.
In all cases $\Lambda=1$~TeV.}
	\label{fig:visibleLHC}
\end{figure}

Even when $\phi_2$ decays into charged fermions,
the overall decay may appear invisible if $\phi_2$
decays outside the LHC detectors. As a reference,
we consider $c\tau\lesssim 5$~m, corresponding to
$\Gamma_{\phi_2}\gtrsim 4\times10^{-8}$~eV.
\footnote{This requirement is much stronger than the
requirement of $\phi_2$ decaying before Big-Bang
nucleosynthesis, $\tau_{\phi_2}\lesssim 1$~s
\cite{Casas:2017jjg}.}
In Fig.~\ref{fig:visibleLHC}, the regions below the
curves correspond to smaller decay widths and hence
longer proper decay lengths for the different
interactions. In the limit where $\phi_2$ escapes
detection, the bound on $C_{H12}$ follows from the
invisible Higgs width and is shown by the dashed
lines in Fig.~\ref{fig:hwidth2}. The corresponding result for the $Z$-mediated decay is shown in Fig.~\ref{fig:visibleLHC_Z} in Appendix~\ref{app:zcurrent}.

\section{Dark matter constraints}
\label{sec:darkmatter}

\subsection{Thermal relic abundance}
\label{sec:relic}

The off-diagonal Higgs portal of Eq.~\ref{eq:lhportal}
allows for efficient DM annihilation through
coannihilation without inducing elastic dark
matter--nucleon scattering at tree level through
single Higgs exchange.
Our scenario is similar to the extended scalar
Higgs portal of Ref.~\cite{Casas:2017jjg}, but
involves complex scalars with the transitions
between them described by the operators introduced
in Eqs.~\ref{eq:llyukawa}--\ref{eq:emver}.
We assume a standard thermal history and identify
the parameters that reproduce the observed dark
matter relic abundance,
$\Omega_{\phi_1}h^2=0.12$~\cite{Planck:2018vyg}.
In our combined analysis, we also allow for
$\Omega_{\phi_1}h^2<0.12$, in which case $\phi_1$
constitutes only a fraction of the dark matter.

Assuming kinetic equilibrium with the SM thermal
bath and chemical equilibrium between the two
scalar species during freeze-out, the relic
abundance is determined by the effective thermally
averaged annihilation cross section
\cite{Gondolo:1990dk,Griest:1990kh},
\begin{equation}
\langle\sigma_{\rm eff}v\rangle=
\frac{\langle\sigma_{11}v\rangle
+2w\langle\sigma_{12}v\rangle
+w^2\langle\sigma_{22}v\rangle}{2(1+w)^2},
\label{eq:coann_complex}
\end{equation}
where $\sigma_{ij}$ denotes annihilation of
$\phi_i\phi_j^\dagger$ into SM particles and
\begin{equation}
w\simeq(1+\Delta)^{3/2}e^{-x\Delta},
\label{eq:coann_weight}
\end{equation}
with $x=m_{\phi_1}/T$ and
$\Delta=(m_{\phi_2}-m_{\phi_1})/m_{\phi_1}$.
The factor of two in the denominator of
Eq.~\eqref{eq:coann_complex} accounts for the
particle and antiparticle degrees of freedom in
a symmetric dark matter population.

For annihilation through an $s$-channel Higgs
boson, the contribution from $C_{H11}$ is not
Boltzmann suppressed, whereas those from $C_{H12}$
and $C_{H22}$ carry one and two powers of $w$,
respectively. The mixed Higgs portal can nevertheless
dominate when the diagonal couplings are sufficiently
small, particularly in the vicinity of the Higgs
resonance, $m_{\phi_1}+m_{\phi_2}\simeq m_H$.

The off-diagonal dimension-six operators also
contribute to coannihilation and can maintain chemical
equilibrium through conversions between the two
scalar species. As an example of coannihilation driven by dimension-six
operators, we consider a purely muon-flavoured contact
interaction in addition to the mixed Higgs portal,
allowing the observed relic abundance to be reproduced
even when coannihilation through the Higgs portal alone
is insufficient.

For the couplings considered here, with $|C_{H12}|\lesssim10^{-2}$ and $C_{H11}, C_{H22}\sim|C_{H12}|^2/16\pi^2$, theoretical constraints from vacuum stability and perturbativity are not relevant.

\subsection{Numerical evaluation and the Higgs resonance}
\label{sec:relic_calc}
We calculate the thermal abundance with \texttt{micrOMEGAs}~7.1.1
\cite{Belanger:2026asz}, using a CalcHEP implementation of the interactions
in Sec.~\ref{sec:framework}. For the contact-interaction benchmark we take $\Lambda=1$~TeV
and set the two off-diagonal scalar lepton coefficients in Eq.~\ref{eq:llyukawa} to unity
for electrons and muons. For the reference scenario, we also include
loop-suppressed diagonal leptonic contact coefficients
of $1/(16\pi^2)$, setting the remaining contact
coefficients and the derivative $Z$ interaction to zero. For the photon-mediated benchmark, we take
$C_{\phi\phi A}=1$ with $\Lambda=1~\mathrm{TeV}$, and the ordinary SM
Higgs-mediated annihilation channels retained in both cases.  We take $C_{H11}=C_{H22}=|C_{H12}|^2/(16\pi^2)$ as our reference scenario,
since both couplings can be generated radiatively with
this characteristic size 
\cite{Casas:2017jjg}.
We examine the effects of these contributions for the
relic abundance and direct detection, as well as the effect
of larger values of $C_{H22}$. As a check of our relic-density calculation, we reproduce
part of the results of Ref.~\cite{Casas:2017jjg} for the corresponding scalar Higgs portal scenario, finding good agreement.

An accurate treatment of the Higgs resonance is
necessary for these calculations.
The inclusive Higgs-mediated annihilation rate
into SM particles for a scalar pair
$\phi_i\phi_j^\dagger$ contains the factor
\begin{equation}
\frac{|C_{Hij}|^2v^2
\Gamma_{H^*\to{\rm SM}}(\sqrt{\hat s})}
{(\hat s-m_H^2)^2+m_H^2\Gamma_H^2},
\label{eq:coann_resonance}
\end{equation}
up to kinematic factors, where $\sqrt{\hat s}$
is the invariant mass of the annihilating pair and
$\Gamma_H$ is the width entering the Higgs propagator.
We use
\begin{equation}
\Gamma_H=\Gamma_H^{\rm SM}
+\Gamma_{11}+\Gamma_{12}+\Gamma_{22},
\qquad \Gamma_H^{\rm SM}\simeq4.1~{\rm MeV},
\label{eq:coann_hwidth}
\end{equation}
with $\Gamma_{ij}$ denoting the kinematically
allowed two-body Higgs partial widths given in
Sec.~\ref{sec:higgsdecay}, including both
charge-conjugate mixed channels in $\Gamma_{12}$.
The nonresonant exotic four-body widths are
neglected in this expression.

 In the CalcHEP model, the tree-level SM partial widths do not in general
reproduce the physical inclusive Higgs width used in the propagator. Since
the SM partial widths determine the numerator of Eq.~\eqref{eq:coann_resonance},
this mismatch would bias the relic density close to the pole. To consistently describe annihilation near the Higgs
resonance, we adjust the effective bottom- and charm-quark
Yukawa couplings in the CalcHEP implementation and
include final states containing off-shell $W$ and $Z$
bosons, reproducing the inclusive SM Higgs width
at the pole.

When determining the relic-density contours by
varying $C_{H12}$, we select the first crossing
at which the abundance decreases through
$\Omega_{\phi_1}h^2=0.12$. The dependence of the Higgs width on the portal
couplings means that the abundance need not be a
monotonic function over an arbitrarily large
coupling range. We focus on the branch relevant
to the perturbative, relatively small-width regime.

\subsection{Direct and indirect detection}
\label{sec:directdetection}

Dark matter--nucleon scattering occurs at tree level
through the diagonal Higgs portal coupling $C_{H11}$.
The corresponding spin-independent cross section is
\begin{equation}
\sigma_{\rm SI}^{N}=
\frac{|C_{H11}|^2 f_N^2 m_N^2\mu_{1N}^2}
{4\pi m_H^4m_{\phi_1}^2},
\label{eq:coann_dd}
\end{equation}
where $\mu_{1N}$ is the DM--nucleon reduced mass
and $f_N$ parametrizes the scalar Higgs--nucleon
matrix element.
Taking $f_N=0.30$, the LZ results~\cite{LZ:2024zvo}
constrain $|C_{H11}|\lesssim10^{-3}$ for DM masses
around 50--60~GeV, assuming that $\phi_1$ accounts
for the observed DM abundance. These constraints are relaxed if $\phi_1$
constitutes only a fraction of the dark matter.

As pointed out in Ref.~\cite{Casas:2017jjg},
the mixed Higgs portal generates radiative
contributions to the diagonal coupling of order
\begin{equation}
\delta C_{H11}\sim\frac{|C_{H12}|^2}{(4\pi)^2}.
\label{eq:coann_loop}
\end{equation}
Assuming this relation, the direct detection limit
on $C_{H11}$ translates into an approximate bound
of $|C_{H12}|\lesssim0.4$ for
$m_{\phi_1}\simeq55$~GeV.
This is considerably weaker than the Higgs decay
constraints in the region of interest.
The precise size of the radiative corrections
depends on the scalar potential and the
renormalization conditions.
While the imposed $\mathbb{Z}_2$ symmetry forbids
cubic interactions among the dark scalars,
quartic scalar interactions can give rise to
additional radiative corrections involving
$C_{H22}$, which does not contribute to elastic
scattering of $\phi_1$ at tree level.

The coupling $C_{DH11}$ is also strongly constrained
by direct detection through $Z$ exchange
\cite{Dominguez:2024gxh}.
Similarly, the diagonal quark operators involving
$\phi_1$ in Eq.~\ref{eq:qqyukawa} contribute to
elastic DM--nucleon scattering and are subject to
stringent direct detection constraints, as discussed
for the corresponding real-scalar operators in
Ref.~\cite{Roy:2025pht}.
The diagonal electron operator can also induce
DM--electron scattering.
In contrast, a single insertion of an off-diagonal
operator induces inelastic scattering,
$\phi_1 N\to\phi_2 N$, or the corresponding process
with electrons, which is kinematically forbidden
for the mass splittings relevant to our analysis.
The direct detection constraints on the diagonal
couplings therefore do not directly apply to the
off-diagonal couplings responsible for the decay
of $\phi_2$. This allows the heavier scalar to decay within the detector while satisfying the tree-level direct-detection constraints.

Since the heavier scalar has decayed
by the present epoch, the coannihilation channels are
no longer operative, and small diagonal couplings
suppress present-day dark matter annihilation.
Indirect detection signals are therefore suppressed in the coannihilation scenarios considered here.

\section{Collider analysis}
\label{sec:analysis}

\begin{figure}[t]
    \centering
    \begin{tikzpicture}[>=Latex, every node/.style={font=\small}]

        \node (pp)   at (0,0)       {$pp$};
        \node (Z)    at (1.8,0.9)   {$Z$};
        \node (H)    at (1.8,-0.9)  {$H$};

        \node (jj)   at (3.8,0.9)   {$jj$};
        \node (dm1)  at (3.8,-0.3)  {$\phi_1^\dagger$};
        \node (dm2)  at (3.8,-1.5)  {$\phi_2$};

        \node (dm3)  at (5.8,-0.9)  {$\phi_1$};
        \node (ll)   at (5.8,-2.1)  {$\ell^+\ell^-$};

        \draw[->] (pp) -- (Z);
        \draw[->] (pp) -- (H);
        \draw[->] (Z) -- (jj);
        \draw[->] (H) -- (dm1);
        \draw[->] (H) -- (dm2);
        \draw[->] (dm2) -- (dm3);
        \draw[->] (dm2) -- (ll);

    \end{tikzpicture}
    \caption{Schematic representation of the signal
    process considered in the collider analysis,
    with $\ell=e,\mu$. The two stable scalars
    $\phi_1$ and $\phi_1^\dagger$ give rise to
    $\MET$. The charge-conjugate decay chain is
    also included.}
    \label{fig:zh_cascades}
\end{figure}
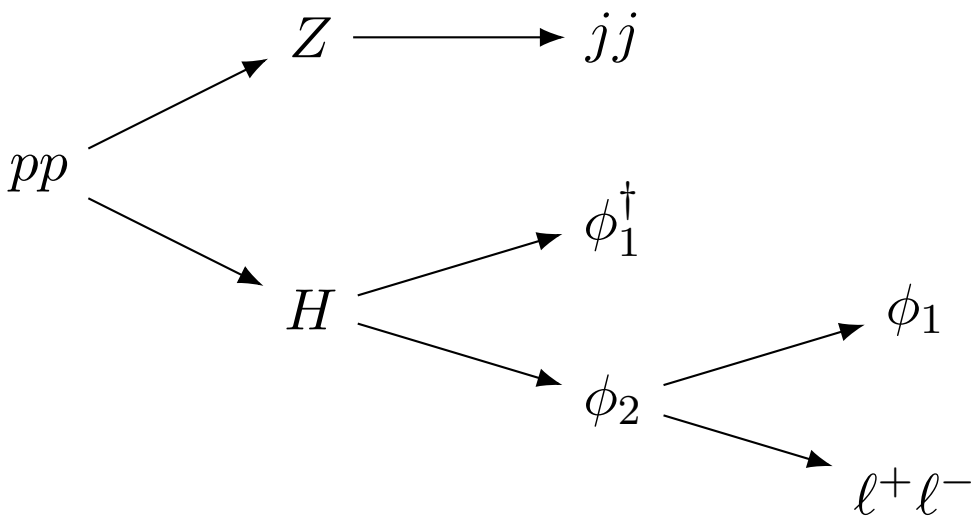

Following Ref.~\cite{Dawson:2025dmi}, we focus on the
associated Higgs production channel
$pp\to ZH,~Z\to jj,~H\to\ell^+\ell^-+\MET$
with $\ell=e,\mu$~\cite{Aguilar-Saavedra:2022xrb}.
Although gluon fusion and vector boson fusion have
larger Higgs production cross sections, the choice
of associated $ZH$ production is motivated by the
lower backgrounds and the additional handle for
signal identification provided by the reconstruction
of the $Z$ boson
\cite{Aguilar-Saavedra:2022xrb,Dawson:2025dmi}.
The signal decay chain considered in our analysis
is schematically depicted in Fig.~\ref{fig:zh_cascades}.

The SM processes that can mimic the signal final state $jj+\ell^+\ell^-+\MET$ are
\begin{align}
pp\to&~ ZH,\ ZZ,\ ZZZ,\ WWZ,\ t\bar{t}Z,\ tWZ,\ t\bar{t}.
\label{eq:backgrounds}
\end{align}
The SM $ZH$ background arises from the Higgs decay modes $H\to ZZ^*,WW^*\to\ell^+\ell^-\nu\bar{\nu}$. For the other backgrounds, the leptons and the jets originate from the decays of the gauge bosons or the top quarks, with additional jets coming from the QCD radiation. The $\MET$ arises from neutrinos in the final state or from imperfect reconstruction of the visible particles, as in the case of $ZZ\to jj\ell^+ \ell^-$ background.

The leading-order cross sections for the SM backgrounds and illustrative signal scenarios subject to the basic selection criteria are given in Table~\ref{tab:cross_sections}.
\begin{table}[t]
	\centering
	\small
	\begin{tabular}{c|ccc|ccc}
		\hline\hline
		& \multicolumn{3}{c|}{Contact}
		& \multicolumn{3}{c}{Photon-mediated} \\
		$m_{\phi_1}$ [GeV] & 25 & 45 & 55 & 25 & 45 & 55 \\
		\hline
		$\sigma$ [fb] 
		& 2.57 & 0.199 & 0.00184 
		& 0.702 & 0.0885 & 0.0013 \\
		\hline\hline
	\end{tabular}
	
	\vspace{2mm}
	
	\setlength{\tabcolsep}{4pt}
	\begin{tabular}{c|cccccccc}
		\hline\hline
Process & ZH-lep & ZH-W & ZZ & ZZZ & WWZ
& $t\bar{t}Z$ & $tWZ$ & $t\bar{t}$-inc \\
\hline
$\sigma$ [fb] & 0.05 & 0.06 & 547 & 0.33 & 2.26
& 17.7 & 6.7 & 45719 \\
\hline\hline
	\end{tabular}
	\caption{Leading-order parton-level cross sections for the
signal (upper panel) and SM backgrounds (lower panel) at
$\sqrt{s}=14$~TeV, with the selection requirements
$p_T(j)>20$~GeV, $p_T(\ell_1)>20$~GeV and
$p_T(\ell_2)>10$~GeV.
For the signal, we take $m_{\phi_2}=60$~GeV,
$C_{H12}=0.003$ and $C_{H11}=C_{H22}=0$. ZH-lep (ZH-W) denotes $ZH$ with $H\to ZZ^*$ ($H\to WW^*$) followed by leptonic decays.}
	\label{tab:cross_sections}
\end{table}

\subsection{Simulation and kinematic variables}
We implement both the Higgs portal and the $\phi_2\to \phi_1$ mechanisms of Section~\ref{sec:framework}
in \texttt{FeynRules}~\cite{Alloul:2013bka} to produce UFO model files. These are then used to generate signal and background events for $pp\rightarrow ZH, H\rightarrow {\textrm{semi-visible~ final~ states}}$ in \nolinkurl{MadGraph5}~\cite{Alwall:2014hca} at leading order, with the NNPDF2.3 LO parton
distribution functions \cite{Ball:2012cx}, and $\sqrt{s}=14$ TeV. The renormalization and factorization scales are set to the partonic center-of-mass energy $\sqrt{\hat{s}}$.  The parton-level events are processed as usual with \nolinkurl{Pythia8}~\cite{Sjostrand:2006za,Bierlich:2022pfr} to simulate parton showering and hadronization, and detector effects are incorporated using \nolinkurl{Delphes3}~\cite{deFavereau:2013fsa}, configured with the CMS detector card.

We closely follow the analysis strategy of
Ref.~\cite{Dawson:2025dmi}, with the following
basic selection requirements:
\begin{itemize}
\item We require exactly two leptons with
$p_T(\ell_1)>20$~GeV for the leading lepton,
$p_T(\ell_2)>10$~GeV for the subleading lepton,
and $|\eta_\ell|<2.5$.

\item We reconstruct jets using
\texttt{FastJet~3.3.2}~\cite{Cacciari:2011ma}
with the anti-$k_T$ algorithm
\cite{Cacciari:2008gp} and a radius parameter
$R=0.4$, retaining jets with
$p_T(j)>20$~GeV and $|\eta_j|<4.0$.

\item To identify $b$-jets, we match the
reconstructed jets to $b$ quarks at the parton
level, requiring them to lie within $|\eta|<2.5$
and within a cone of $\Delta R<0.3$ around the
jet axis. After the kinematic cuts, the resulting
$b$-tagging efficiency varies mildly between
processes, with typical values of 0.78--0.86.
Events containing a tagged $b$-jet are vetoed.

\item For the inclusive $t\bar t$ background,
we use the MLM approach~\cite{Mangano:2006rw}
with $\texttt{XQcut}=20$~GeV and
$\texttt{Qcut}=30$~GeV to match the partonic
jets to those from the parton shower
\cite{Alwall:2007fs}.
\end{itemize}

To study the basic features of the signal and
background kinematics, we consider the missing
transverse energy ($\MET$), the dilepton invariant
mass ($M_{\ell\ell}$), the azimuthal separation
between the two leptons ($\Delta\phi(\ell,\ell)$),
and the dilepton--$\MET$ transverse mass, defined as
\begin{align}
M_T^2(\ell,\ell,\MET)
&= \big(p_{T1}+p_{T2}+\MET\big)^2  - \left|
\vec{p}_{T1}+\vec{p}_{T2}+\vec{p}_T^{\,\rm miss}
\right|^2.
\label{eq:mt_llmet}
\end{align}

\begin{figure}
	\centering
    \includegraphics[width=0.49\linewidth]{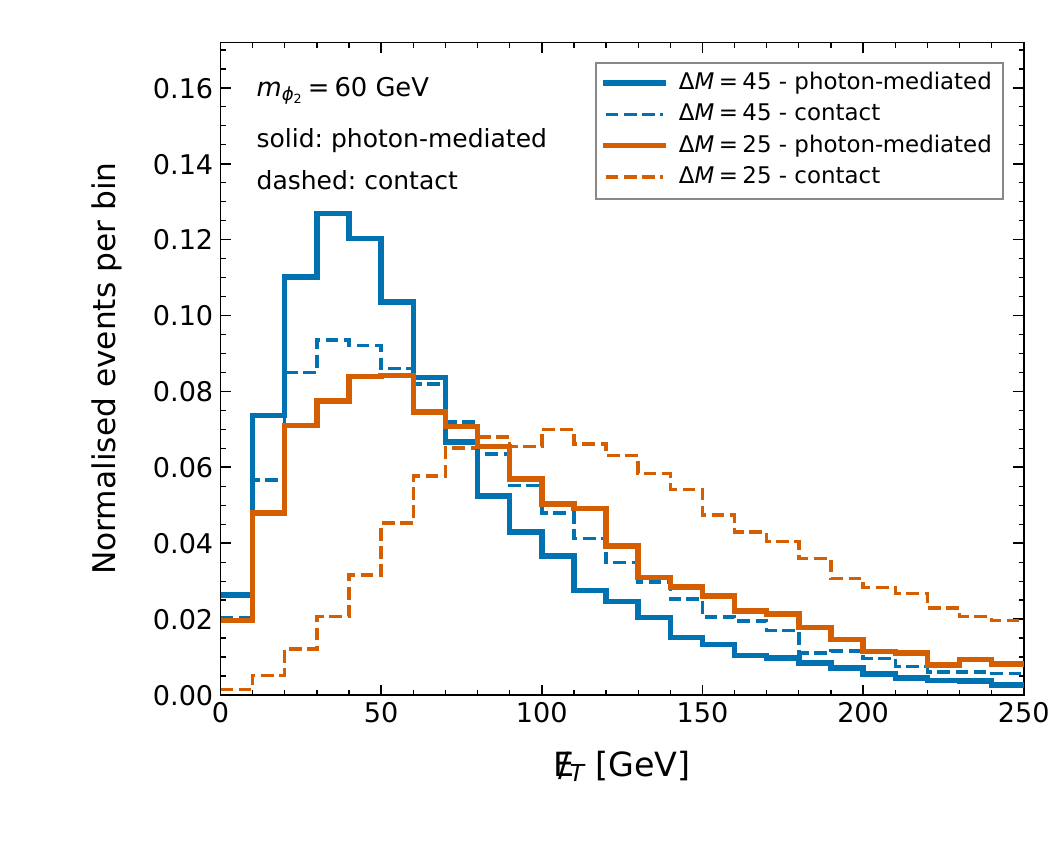}\includegraphics[width=0.49\linewidth]{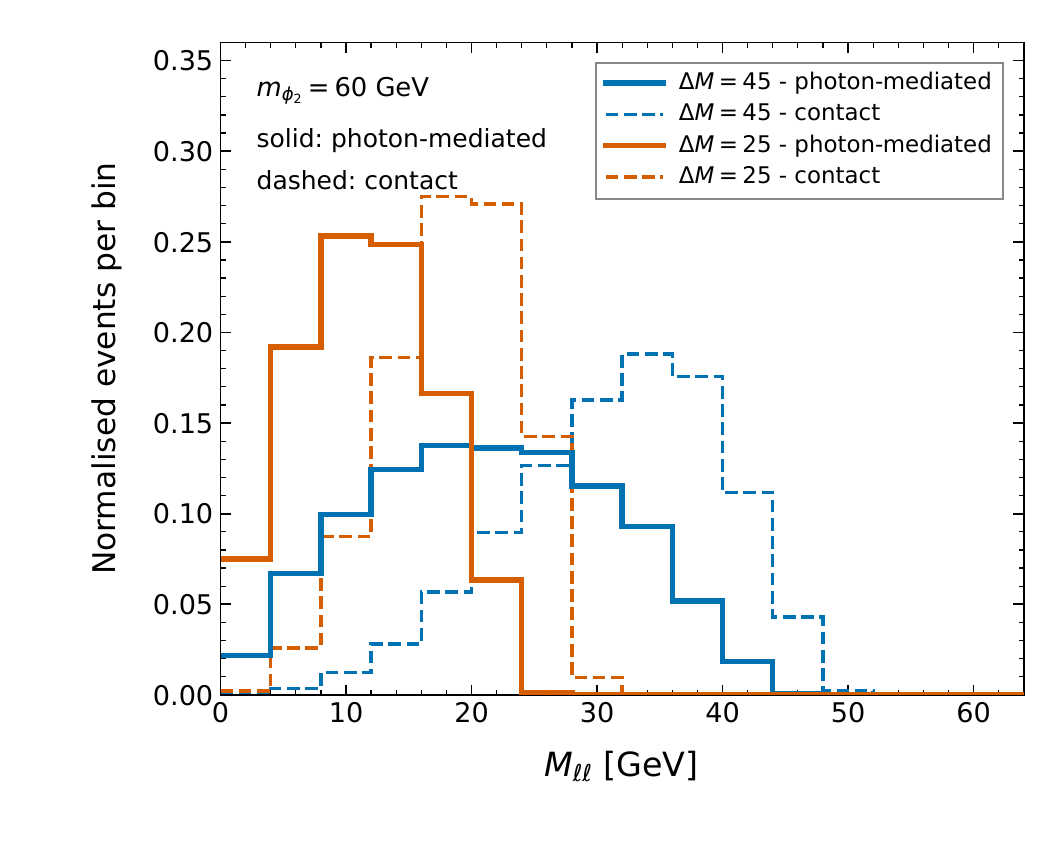}
    \includegraphics[width=0.49\linewidth]{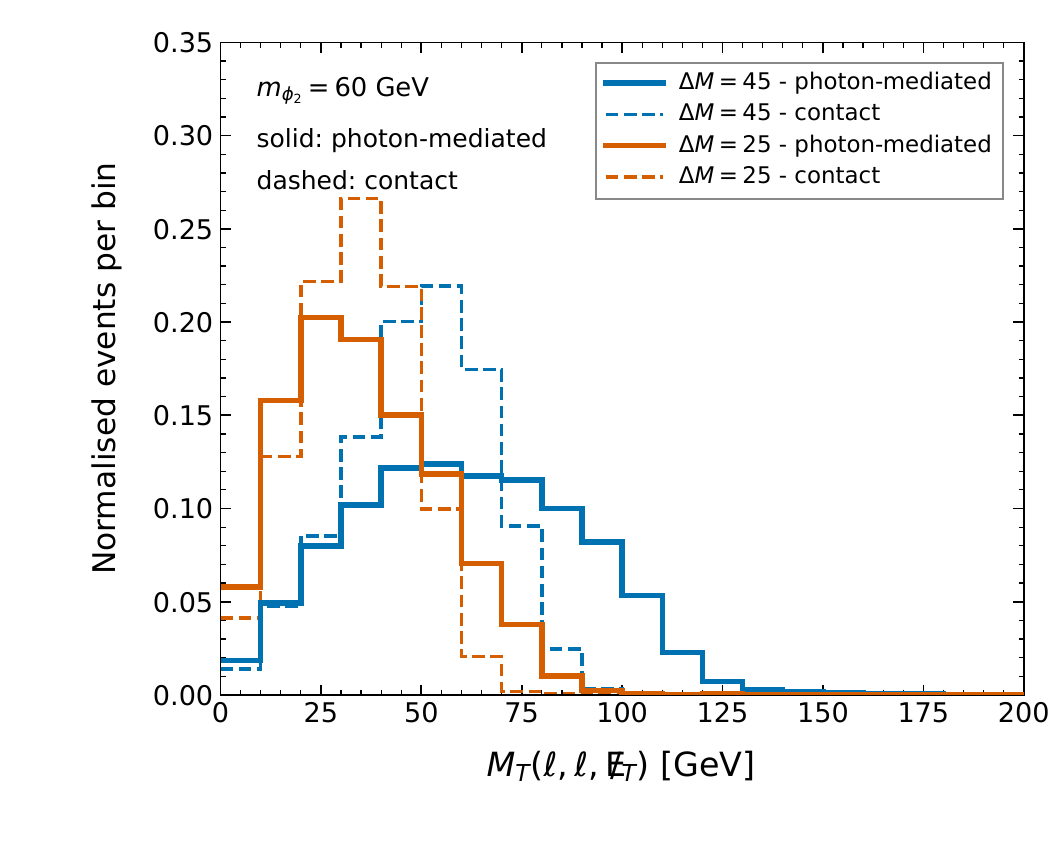}\includegraphics[width=0.49\linewidth]{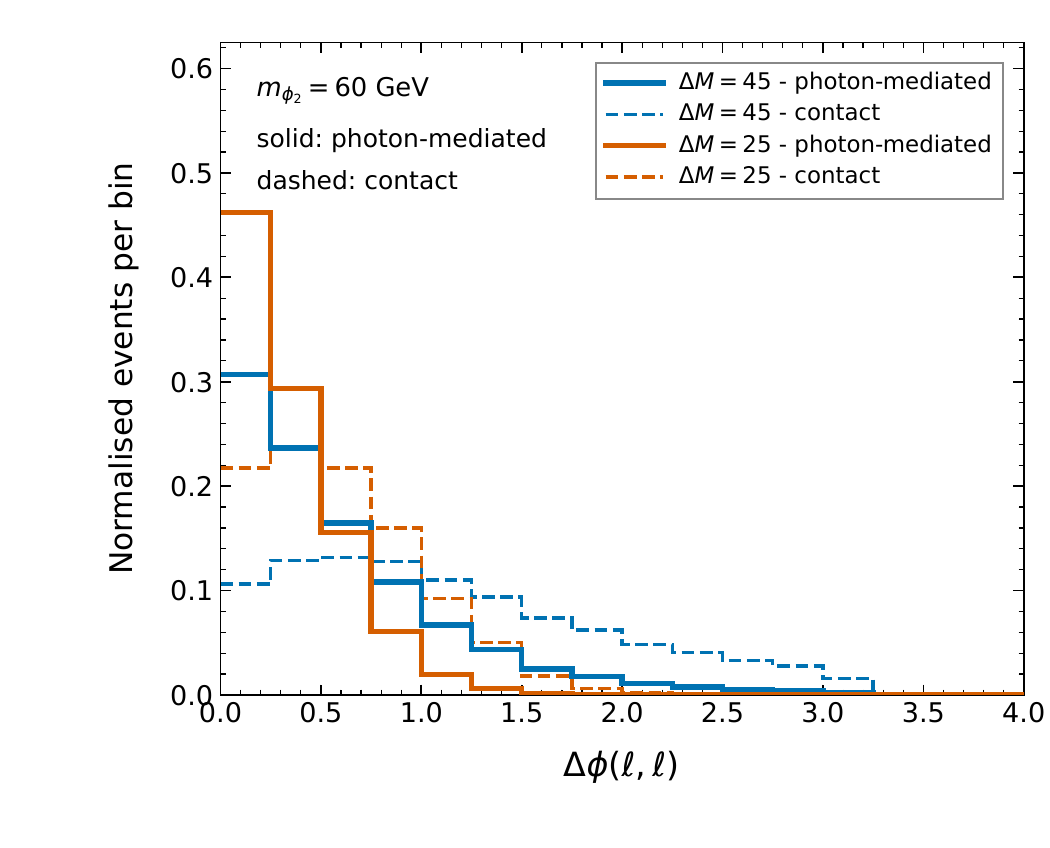}
	\caption{Normalised kinematic distributions of $\MET$,
$M_{\ell\ell}$, $M_T(\ell,\ell,\MET)$ and
$\Delta\phi(\ell,\ell)$ for the photon-mediated (solid)
and contact-mediated (dashed) scenarios, with
$m_{\phi_2}=60$~GeV and mass splittings
$\Delta M=25$ and 45~GeV.}
	\label{fig:distribs_compare}
\end{figure}

We first compare the signal kinematics for the two different mechanisms responsible for the $\phi_2\to\phi_1\ell^+\ell^-$ decay. In Fig.~\ref{fig:distribs_compare}, we show selected kinematic distributions for both the photon-mediated and contact interactions, taking $m_{\phi_2}=60$~GeV
and two representative values of the mass splitting
$\Delta M\equiv m_{\phi_2}-m_{\phi_1}$.

As expected from the decay spectra discussed in Appendix~\ref{app:spectra}, the photon-mediated interaction favours smaller dilepton invariant masses compared to the contact interaction. The different decay kinematics are also reflected in the transverse mass and the angular separation between the two leptons. For smaller mass splittings, the leptons are softer, and the transverse momentum requirements preferentially select events with a larger boost of $\phi_2$.

\begin{figure}
	\centering
    \includegraphics[width=0.49\linewidth]{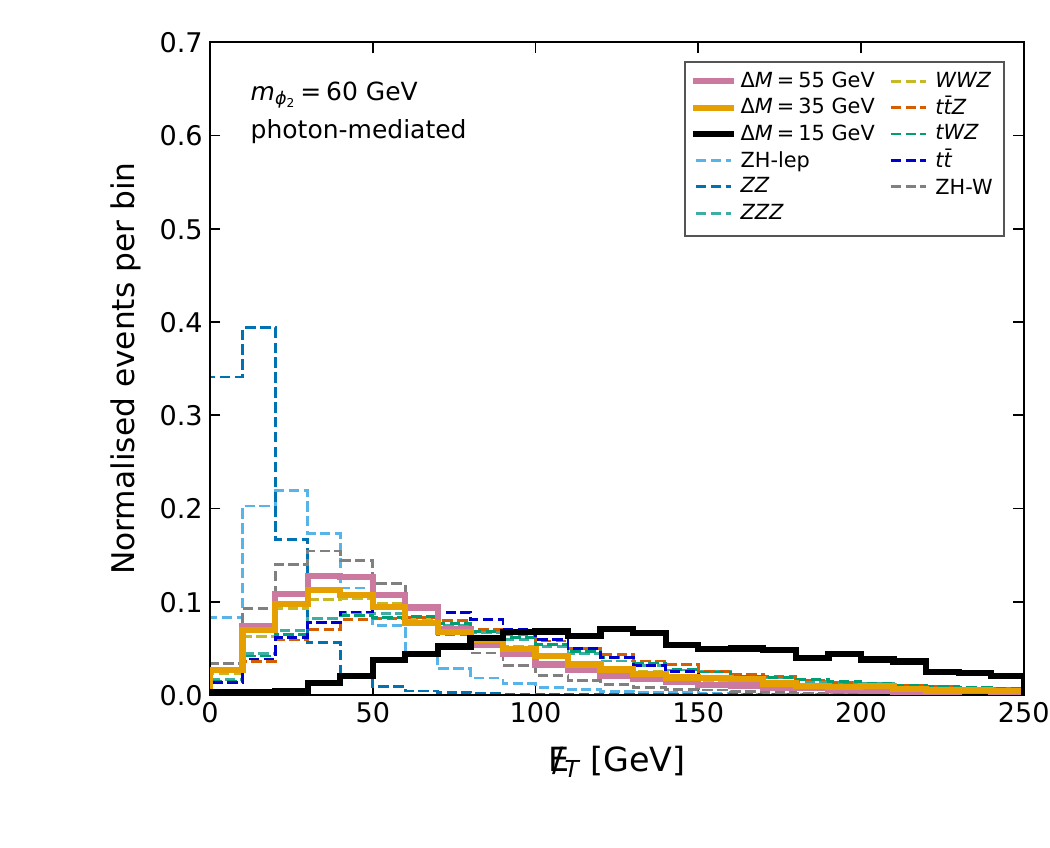}\includegraphics[width=0.49\linewidth]{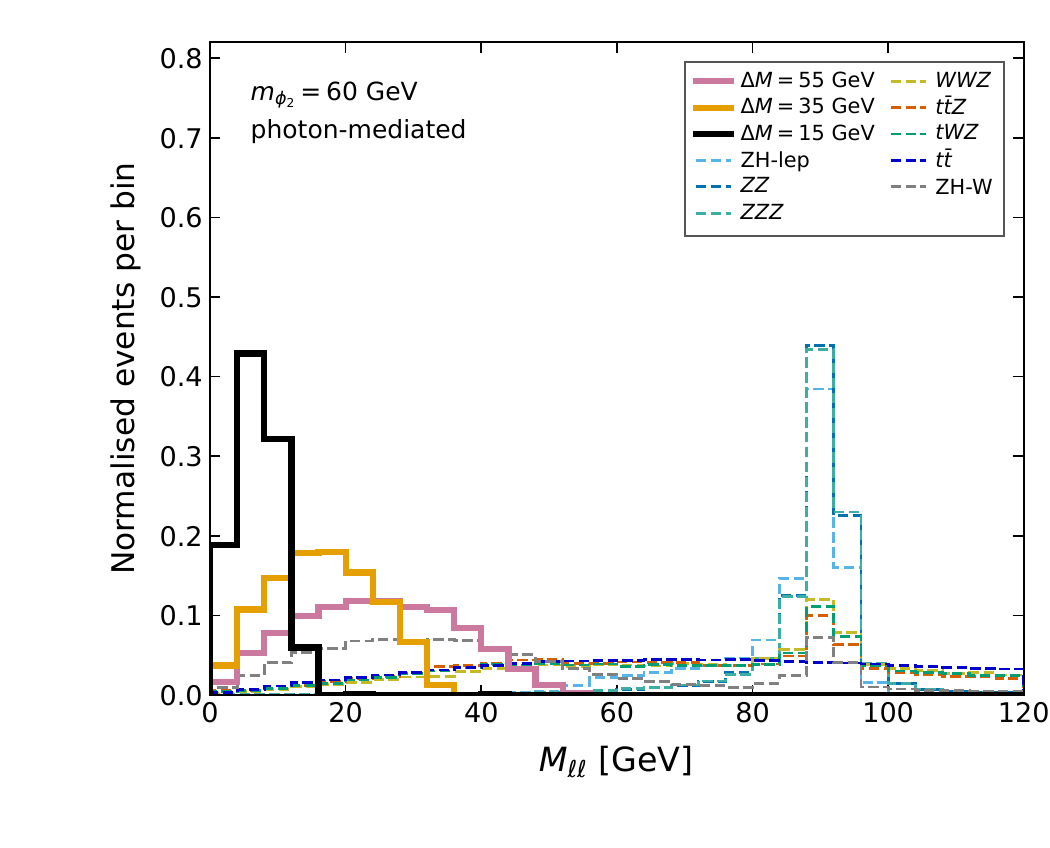}
    \includegraphics[width=0.49\linewidth]{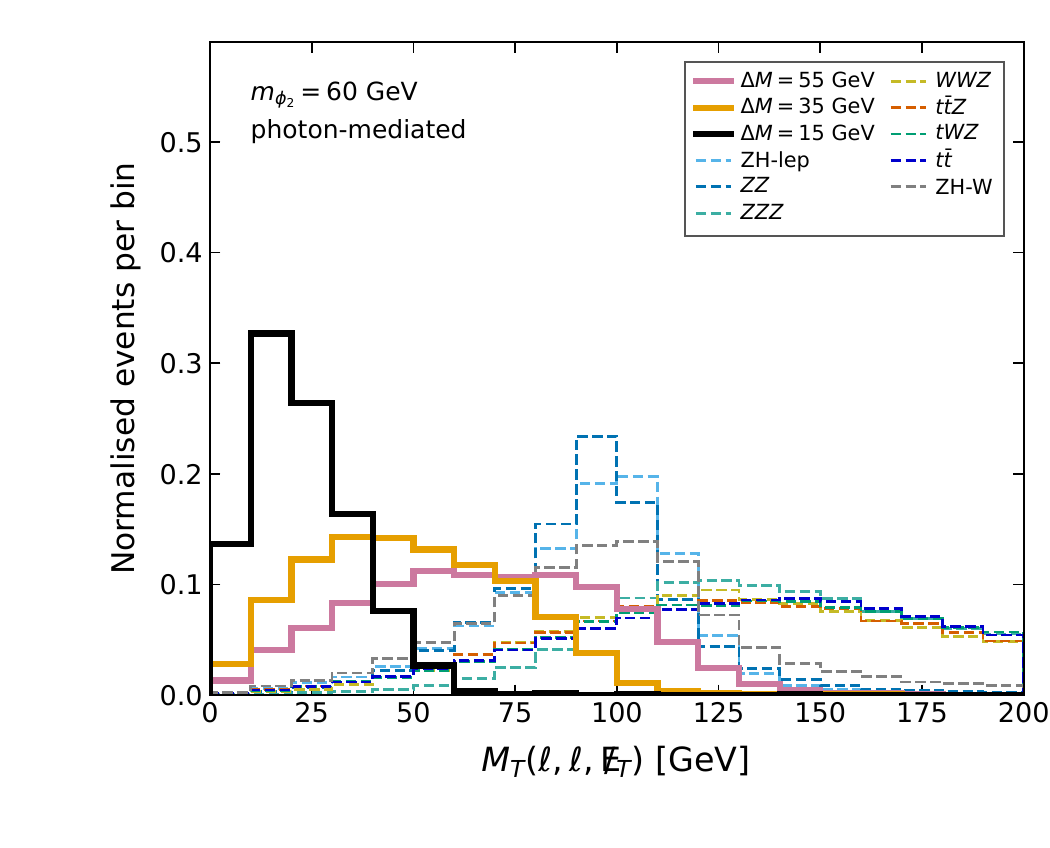}\includegraphics[width=0.49\linewidth]{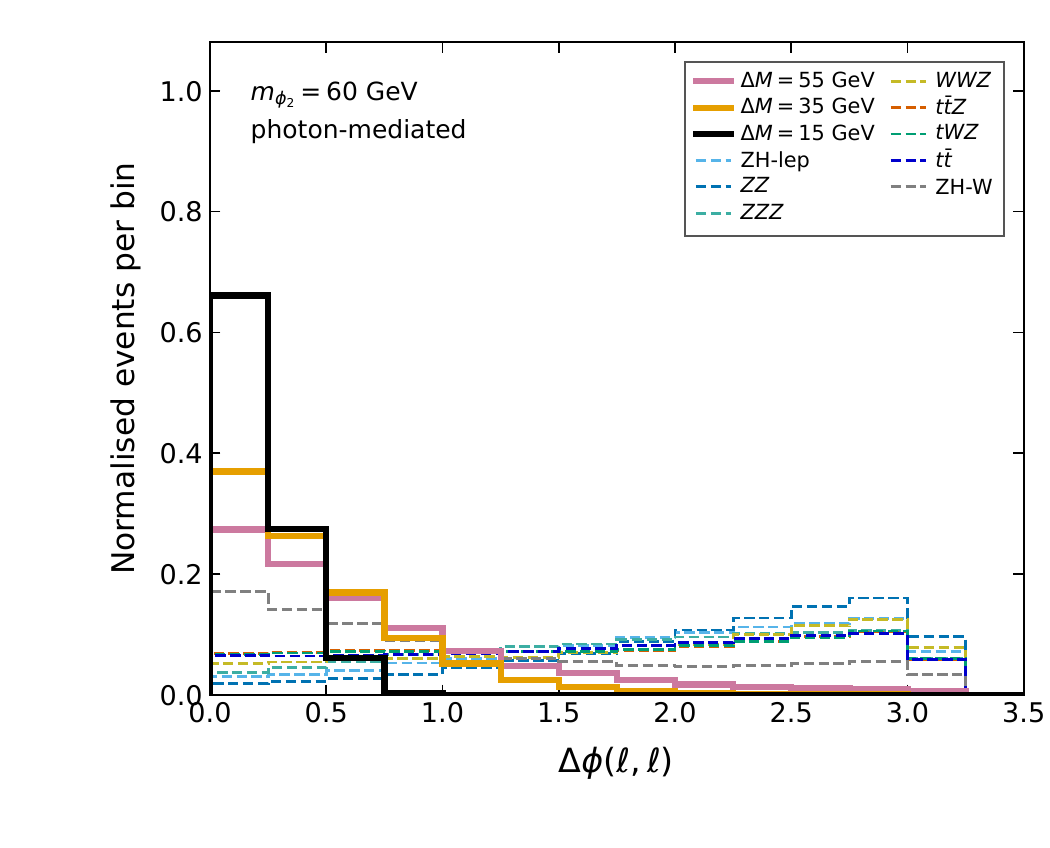}
	\caption{Normalised kinematic distributions of $\MET$,
$M_{\ell\ell}$, $M_T(\ell,\ell,\MET)$ and
$\Delta\phi(\ell,\ell)$ for the photon-mediated signal
(solid lines), with $m_{\phi_2}=60$~GeV and
$\Delta M=15$, 35 and 55~GeV, together with the SM
backgrounds (dashed lines).
The distributions are shown before the multivariate
selection.}
	\label{fig:distribs}
\end{figure}

To illustrate the differences between the signal and background kinematics, in Fig.~\ref{fig:distribs} we show the corresponding distributions for the SM
backgrounds together with the photon-mediated signal for different values of $\Delta M$.
For clarity, we show only one of the two signal scenarios, although both are considered in the subsequent multivariate analysis.

The dilepton invariant mass provides a useful
discriminant, since for the signal it satisfies
$M_{\ell\ell}\leq\Delta M$ at the parton level,
whereas several of the backgrounds exhibit a peak
around the $Z$ boson mass. The signal events also
tend to have smaller azimuthal separations between
the two leptons, particularly for small mass
splittings. The transverse mass defined in
Eq.~\eqref{eq:mt_llmet} is particularly useful in
separating the signal from the non-Higgs backgrounds.
For on-shell Higgs decays, the signal distribution
has a kinematic upper bound at $m_H\simeq125$~GeV,
up to reconstruction effects, whereas the non-Higgs
backgrounds are not subject to this constraint.
The shape of the signal distribution also depends
on the masses of the invisible particles.

\subsection{Multivariate analysis}

To discriminate the small signal from the large SM
backgrounds, we employ boosted decision trees (BDTs)
with gradient boosting and decorrelation within the
standard ROOT TMVA framework
\cite{Hocker:2007ht,Brun:1997pa}.
In gradient boosting, successive decision trees are
trained to improve the classifier by minimising a
loss function. The combined response of the trees
provides a discriminant for separating the signal
from the backgrounds. 

Since the signal kinematics depend on the masses of the new
scalars and the nature of the transition operator, we train
separate BDTs for each interaction scenario and each value
of $m_{\phi_2}$.
For $m_{\phi_2}=60$~GeV, we use representative training
benchmarks of $m_{\phi_1}=5$, 15, 25, 35 and 45~GeV.
For other mass points, we use the BDT trained at the nearest
available benchmark for the corresponding interaction
scenario and value of $m_{\phi_2}$ to evaluate the signal
sensitivity.
The kinematic variables used in the BDT training are listed
in Table~\ref{tab:bdt_variables}. We randomly select 60\%
of the signal and background events for training, reserving
the remaining 40\% for testing. The individual background
samples are weighted to account for their relative event
rates. The resulting BDT response is used as a single
discriminant to separate the signal from the SM backgrounds.
\begin{table}[h]
    \centering
    \begin{tabular}{cl}
        \hline
        \textbf{Variable} & \textbf{Description} \\
        \hline
        $M_T(\ell,\ell,\MET)$
        & Transverse mass of the dilepton--$\MET$ system \\

        $\MET$
        & Missing transverse energy \\

        $M_{\ell\ell}$
        & Dilepton invariant mass \\

        $p_T(\ell_2)$
        & Transverse momentum of the subleading lepton \\

        $p_T(\ell_1,\ell_2)$
        & Transverse momentum of the dilepton system \\

        $\Delta\phi(\ell_1,\ell_2)$
        & Azimuthal separation between the two leptons \\

        $\Delta\phi(\ell_1,\MET)$
        & Azimuthal separation of $\ell_1$ and $\MET$ \\

        $\Delta\phi(\ell_2,\MET)$
        & Azimuthal separation of $\ell_2$ and $\MET$ \\

        $\Delta\phi(\ell\ell,\MET)$
        & Azimuthal separation of the dilepton system and $\MET$ \\

        $M_T^{\rm min}(\ell,\MET)$
        & Minimum of the two lepton--$\MET$ transverse masses \\

        $M_{jj}$
        & Invariant mass of the two leading non-$b$ jets \\

        $R_T(2)$
        & Ratio of $p_T(j_1)+p_T(j_2)$ to $H_T$ (scalar sum of $p_T$ of all jets) \\

        $\Delta\phi(jj,\MET)$
        & Azimuthal separation of the dijet system and $\MET$ \\

        $M_{\ell\ell jj}$
        & Invariant mass of the two leptons and two leading non-$b$ jets\\

        $N_j^{30}$
        & Number of jets with $p_T>30$~GeV \\

        $N_{\rm non\text{-}b}^{20}$
        & Number of non-$b$ jets with $p_T>20$~GeV \\
        \hline
    \end{tabular}
    \caption{Kinematic variables used in the BDT training. The ranking of these variables in terms of their discriminating power depends on the scalar masses and the nature of the transition operator.}
    \label{tab:bdt_variables}
\end{table}

\begin{figure}[t]
    \centering
    \includegraphics[width=0.49\linewidth]{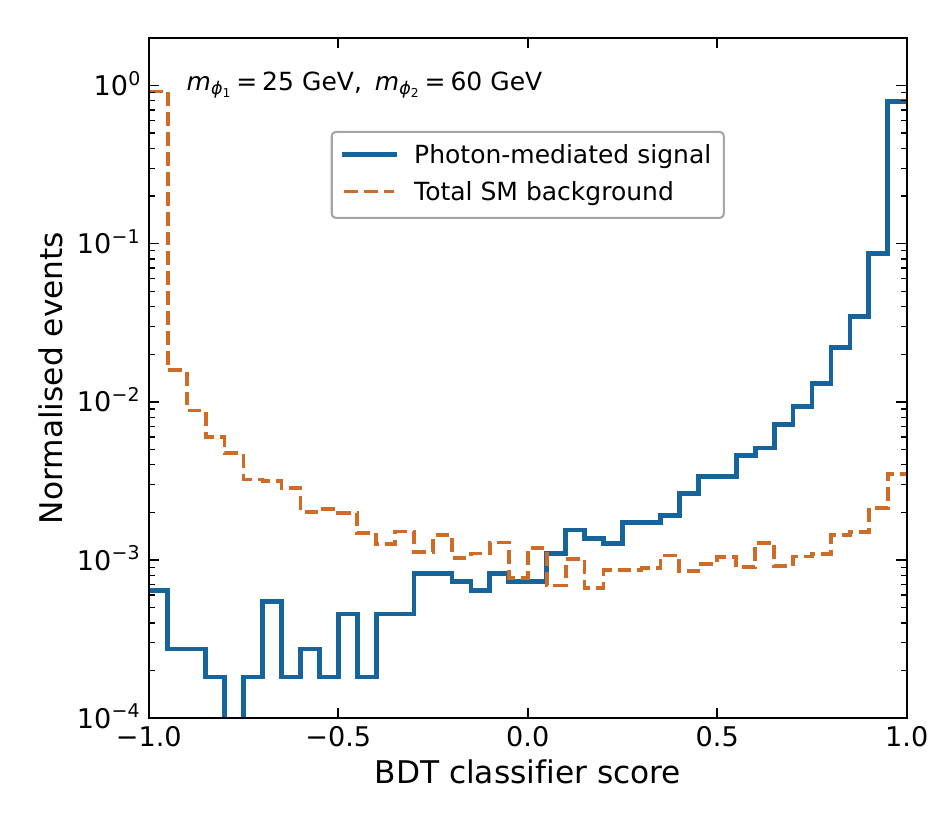}
    \includegraphics[width=0.49\linewidth]{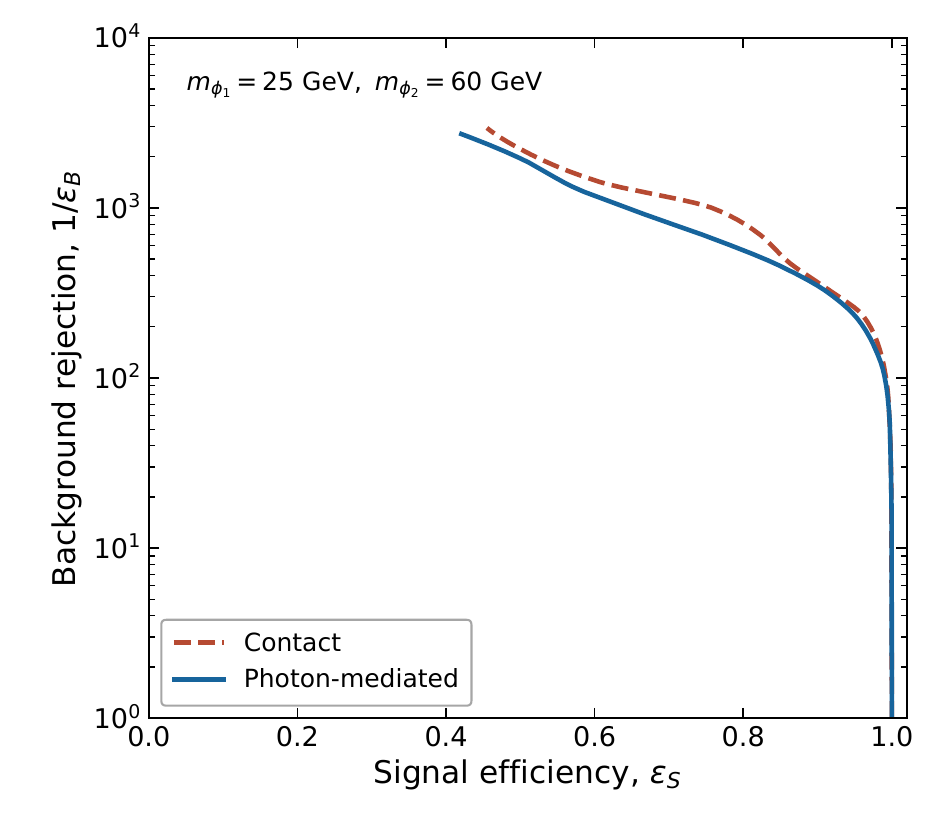}
    \caption{Normalised BDT response distributions for the
photon-mediated signal and the combined SM backgrounds
(left), and background rejection ($1/\epsilon_B$) as a
function of signal efficiency ($\epsilon_S$) for the
contact-mediated and photon-mediated signals (right),
for $m_{\phi_1}=25$~GeV and $m_{\phi_2}=60$~GeV.
The efficiencies are defined with respect to the
corresponding pre-BDT event selections.}
    \label{fig:bdt_performance}
\end{figure}

The discriminating power of the multivariate analysis is
illustrated in Fig.~\ref{fig:bdt_performance} for
$m_{\phi_1}=25$~GeV and $m_{\phi_2}=60$~GeV.
The BDT response exhibits a clear separation between the
signal and the SM backgrounds. Furthermore, the ROC curves
indicate comparable discriminating power for the contact
and photon-mediated scenarios, with a background rejection
of $\mathcal{O}(10^3)$ at a signal efficiency of approximately
$60\%$.

\section{Results}
\label{sec:results}

\subsection{HL-LHC sensitivity to semi-visible Higgs decays}
We first discuss the HL-LHC sensitivity to the new scalars
without requiring $\phi_1$ to account for the observed DM
abundance. The collider sensitivities presented below
assume that $\phi_1$ escapes the detector and that $\phi_2$
decays promptly into the final state considered here.

\begin{figure}
	\centering
    \includegraphics[width=0.85\linewidth]{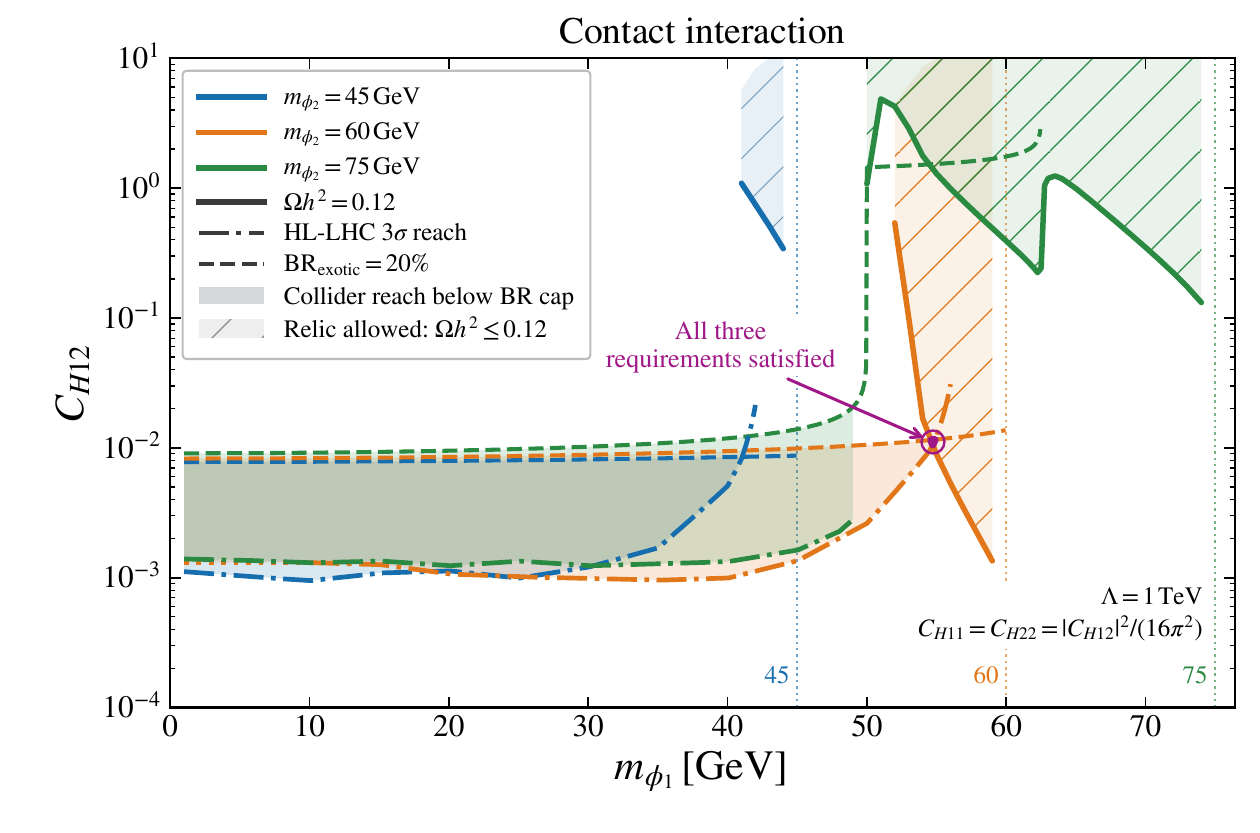}
    \includegraphics[width=0.85\linewidth]{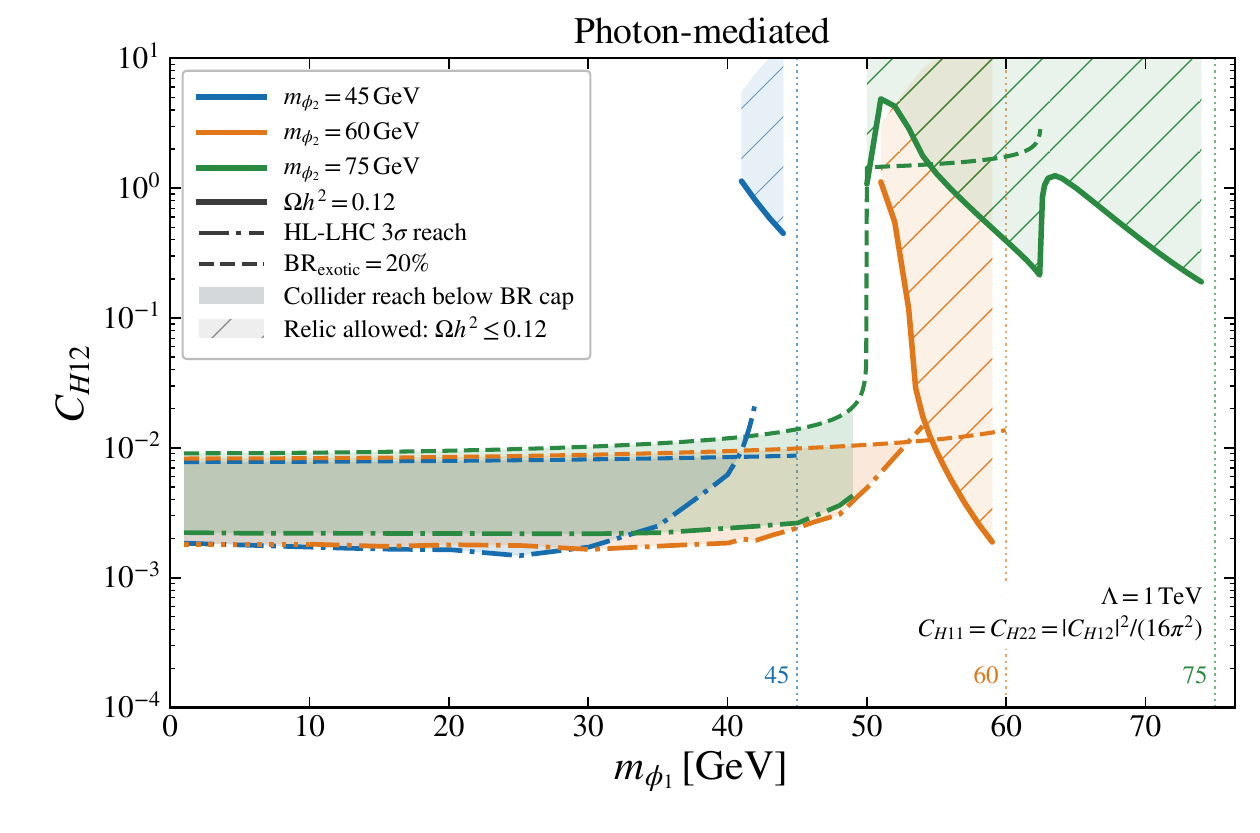}
\caption{\small Relic-density contours and projected HL-LHC $3\sigma$
sensitivity to the mixed Higgs portal coupling $C_{H12}$ for
contact-mediated (top) and photon-mediated (bottom) transitions,
with $m_{\phi_2}=45$, 60 and 75~GeV, represented by blue,
orange and green, respectively.
We take $\Lambda=1$~TeV and
$C_{H11}=C_{H22}=|C_{H12}|^2/(16\pi^2)$ in both scenarios.
For the contact-interaction scenario, the relic-density
calculation also includes loop-suppressed diagonal leptonic
contact coefficients of $1/(16\pi^2)$.
The solid curves correspond to $\Omega_{\phi_1}h^2=0.12$,
while the hatched regions satisfy
$\Omega_{\phi_1}h^2\leq0.12$.
The dash-dotted curves indicate the projected collider reach,
assuming prompt $\phi_2$ decays, and the dashed curves
represent the reference upper limit of 20\% on the total
exotic Higgs branching fraction.
The coloured shading between these curves indicates the
parameter space accessible at the HL-LHC while satisfying
this branching fraction constraint.
The vertical dotted lines mark the corresponding mass
boundaries, $m_{\phi_1}=m_{\phi_2}$. The magenta arrow in the upper panel highlights the region
satisfying all three requirements for $m_{\phi_2}=60$~GeV.}
	\label{fig:sensitivity}
\end{figure}

In Fig.~\ref{fig:sensitivity}, we present the projected $3\sigma$ sensitivity to the mixed Higgs portal coupling
$C_{H12}$ at the HL-LHC with an integrated luminosity of
$3000~\mathrm{fb}^{-1}$, for both the contact and
photon-mediated transitions. We consider three representative values of $m_{\phi_2}$, namely 45, 60 and 75~GeV. The figures also include the relic density contours discussed in Sec.~\ref{sec:relic_calc}, which we return to below.

The signal sensitivity depends on the branching fraction
of the Higgs boson into the mixed scalar pair, the leptonic
branching fraction of $\phi_2$ and the efficiency of the
event selection. In the narrow-width approximation, the
expected number of signal events is given by
\begin{align}
S={}&\mathcal{L}\,\sigma(pp\to ZH)\,
{\rm Br}(Z\to jj) \nonumber\\
&\times {\rm Br}(H\to\phi_{1,2}\phi^\dagger_{2,1})
\nonumber\\
&\times {\rm Br}(\phi_2\to\phi_1\ell^+\ell^-)\,
\epsilon_{\rm sel},
\label{eq:signal_yield}
\end{align}
where $\ell=e,\mu$ and $\epsilon_{\rm sel}$ includes the
acceptance and efficiency of the full event selection,
including the BDT requirement.
The statistical significance is evaluated as
$\mathcal{Z}=S/\sqrt{S+B}$, where $S$ and $B$ are the
expected signal and total background yields after the
multivariate selection, respectively.
The projected sensitivity to $C_{H12}$ is obtained by
requiring $\mathcal{Z}=3$, accounting for the dependence
of the total Higgs width on the portal couplings. We quote statistical sensitivities, without assuming
a specific model for the background systematic
uncertainties at the HL-LHC.

Two effects are particularly important in determining
the behaviour of the sensitivity curves. The partial width
for the mixed Higgs decay decreases as the sum of the scalar
masses approaches the Higgs mass. At the same time, a smaller
mass splitting between the two scalars results in softer
leptons, reducing the signal acceptance.

For $m_{\phi_2}=45$~GeV, the mixed Higgs decay remains
kinematically accessible over the entire range of
$m_{\phi_1}<m_{\phi_2}$, and the loss of sensitivity towards
mass degeneracy is mainly due to the softer leptons.
For $m_{\phi_2}=60$~GeV, the reduction in the phase space
for the Higgs decay also becomes relevant.
For $m_{\phi_2}=75$~GeV, the on-shell mixed Higgs decay
is kinematically forbidden for $m_{\phi_1}\gtrsim50$~GeV,
limiting the region that can be probed through this channel.

The difference in sensitivity between the contact and photon-mediated scenarios arises from both the leptonic branching fraction of $\phi_2$ and the different kinematic distributions discussed in Sec.~\ref{sec:analysis}. While the photon-mediated signal has a smaller cross section owing to the additional decay modes of $\phi_2$, this suppression can be partially compensated by its larger kinematic acceptance in the compressed region. Furthermore, the approximately quadratic dependence of
the signal rate on $C_{H12}$ translates differences in
signal rates into milder differences in coupling sensitivity.
Across the heavy-scalar masses considered, the best
projected $3\sigma$ sensitivities reach
$C_{H12}\simeq(1.0$--$1.3)\times10^{-3}$ and
$(1.5$--$2.2)\times10^{-3}$ for the contact and
photon-mediated scenarios, respectively, assuming
prompt decays.

The projected sensitivities should be compared with the
existing constraints on exotic Higgs decays discussed in
Sec.~\ref{sec:higgsdecay}. For the combined analysis, we
adopt a reference upper limit of 20\% on the total exotic
Higgs branching fraction. While the latter constrains the
total rate of Higgs decays into the new scalars, the
semi-visible channel allows us to probe the mixed portal
and the subsequent decay of the heavier scalar.
These constraints are relevant independently of the
cosmological abundance of $\phi_1$.
Over a substantial region of the parameter space, the
projected sensitivity from semi-visible Higgs decays
extends to values of $C_{H12}$ well below those
constrained by the reference branching fraction limit.

\subsection{Thermal dark matter through the Higgs portal}

We now interpret $\phi_1$ as a thermal dark matter
candidate and investigate how much of the parameter space
favoured by coannihilation can be probed through
semi-visible Higgs decays. In Fig.~\ref{fig:sensitivity},
we overlay the projected HL-LHC sensitivities with the
relic-density contours discussed earlier. The overlap of the hatched and coloured shaded regions
identifies the parameter space simultaneously satisfying
$\Omega_{\phi_1}h^2\leq0.12$, the reference upper limit
of 20\% on the exotic Higgs branching fraction, and
a signal significance of at least $3\sigma$ at the HL-LHC.
For the masses considered, such an overlap is found only
for the contact-mediated transition with
$m_{\phi_2}=60$~GeV, in a narrow region around
$m_{\phi_1}\simeq54$--55~GeV.
No such overlap is found for the photon-mediated transition.

Although small mass splittings favour coannihilation, they also result in softer leptons from the decay of $\phi_2$, making the signal more difficult to observe at the LHC. On the other hand, for larger mass splittings, the mixed portal coupling required to reproduce the observed relic abundance can be sufficiently large to be in conflict with the constraints on exotic Higgs decays. It is the interplay between these effects that determines the region of thermal dark matter accessible through semi-visible Higgs decays.

For $m_{\phi_2}=45$~GeV, the annihilation thresholds
lie well below the Higgs pole, and the values of $C_{H12}$
required to reproduce the observed relic abundance are
too large to satisfy the constraints on exotic Higgs
decays. For $m_{\phi_2}=75$~GeV, the mixed-pair
annihilation threshold crosses the Higgs pole at
$m_{\phi_1}\simeq50$~GeV, where the population of the
heavier scalar is strongly Boltzmann suppressed.
Furthermore, the on-shell mixed Higgs decay is
kinematically forbidden for
$m_{\phi_1}+m_{\phi_2}\geq m_H$. The narrow dip in the $m_{\phi_2}=75$~GeV relic-density contour at $m_{\phi_1}\simeq m_H/2$ arises from resonant $\phi_1\phi_1^\dagger$ annihilation through the radiatively induced diagonal coupling $C_{H11}=|C_{H12}|^2/(16\pi^2)$.
The case with $m_{\phi_2}=60$~GeV is particularly
interesting, since the resonant enhancement of
coannihilation allows for smaller values of $C_{H12}$,
bringing the relic-density contour close to the region
that can be probed at the HL-LHC while satisfying the
Higgs-decay constraints.

For the photon-mediated transition, the effective coupling does not contribute to $\phi_1\phi_1^\dagger$ annihilation, and coannihilation through it alone would require values of $C_{\phi\phi A}$ far larger than those relevant for the collider signal. The relic abundance is then set by the Higgs resonance, as for the contact case, or by additional interactions.

To investigate the $m_{\phi_2}=60$~GeV scenario in
more detail, we perform a finer scan in the region of
small mass splittings for the contact interaction.
We set $C_{H11}=0$ and consider two representative
values of $C_{H22}$, namely zero and $0.012$.
We retain the off-diagonal electron and muon contact
coefficients of unity, setting the diagonal contact
coefficients to zero. In this scenario the electron and muon contact interactions serve only to mediate the prompt decay $\phi_2\to\phi_1\ell^+\ell^-$, which requires coefficients of order $10^{-3}$ for $\Delta M\simeq5$~GeV, well below the value adopted here, and their contribution to coannihilation is subleading near the Higgs resonance. Restricting the transition to muons would therefore leave the relic abundance essentially unchanged and slightly improve the collider reach, as discussed in Sec.~\ref{sec:muon}, while avoiding the LEP constraints on the electron contact interaction.

A nonzero $C_{H22}$ can reduce the mixed portal coupling
required to reproduce the observed relic abundance,
particularly when $2m_{\phi_2}$ is close to the Higgs
pole, as in the scenario considered here.
However, this does not necessarily improve the
prospects for collider detection. The smaller value
of $C_{H12}$ reduces the semi-visible Higgs signal,
while the additional decay mode
$H\to\phi_2\phi_2^\dagger$ further reduces the branching
fraction of the mixed Higgs decay. Moreover, the
subsequent decays of both heavier scalars can give rise
to a four-lepton final state with $\MET$, which is
not targeted by our present analysis.

\begin{figure}
	\centering
    \includegraphics[width=0.8\linewidth]{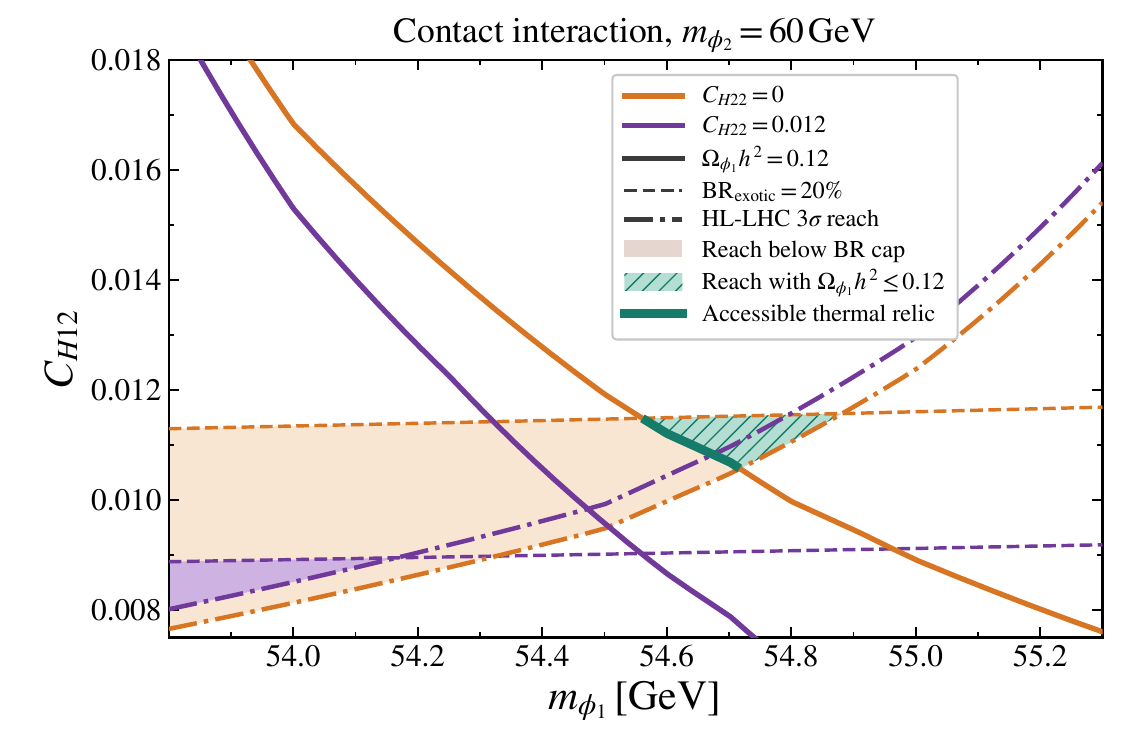}
\caption{Complementarity between the projected HL-LHC
sensitivity, relic abundance and the constraint on the
exotic Higgs branching fraction for the contact
interaction scenario with $\Lambda=1$~TeV,
$m_{\phi_2}=60$~GeV and $C_{H11}=0$.
The orange and violet curves correspond to $C_{H22}=0$
and $0.012$, respectively. The solid, dashed and
dash-dotted curves represent $\Omega_{\phi_1}h^2=0.12$,
the reference upper limit of 20\% on the exotic Higgs
branching fraction and the projected HL-LHC $3\sigma$
reach, respectively.
The shaded regions indicate the parameter space
accessible at the HL-LHC while satisfying the Higgs
branching fraction constraint. The green hatched
region additionally satisfies
$\Omega_{\phi_1}h^2\leq0.12$, with the thick green
segment corresponding to the observed relic abundance.}
	\label{fig:sensitivity3}
\end{figure}

For the contact interaction with $m_{\phi_2}=60$~GeV
and vanishing diagonal Higgs portal couplings, we
find a narrow region around $m_{\phi_1}\simeq54.6$--54.9~GeV
and $C_{H12}\sim10^{-2}$ in Fig.~\ref{fig:sensitivity3},
where the observed relic abundance can be reproduced
while remaining within the projected $3\sigma$
sensitivity of the HL-LHC and satisfying the considered
constraint on the exotic Higgs branching fraction.
Allowing $\phi_1$ to constitute only a fraction of
the observed dark matter abundance slightly extends
this region. For $C_{H22}=0.012$, however, no such
overlap is found within the region shown.
This illustrates the importance of the diagonal Higgs
portal coupling in assessing the collider prospects
for thermal dark matter in a regime where direct
and indirect detection signals are suppressed.
Furthermore, the small mass splitting of around
$5$~GeV makes this a challenging region for collider
searches, motivating dedicated searches for soft
leptons in semi-visible Higgs decays.

\subsection{Muon-mediated coannihilation}
\label{sec:muon}
The sensitivity of semi-visible Higgs searches is not
restricted to scenarios in which the mixed Higgs portal
determines the dark matter relic abundance.
To illustrate this, we consider a purely muonic contact
interaction with coefficient
$C_{\mu\phi12}^{\mu\mu}\equiv
C_{e\phi12}^{22}=C_{e\phi21}^{22}$ in
Eq.~\ref{eq:llyukawa}, which contributes to dark matter
coannihilation as well as to the decay
$\phi_2\to\phi_1\mu^+\mu^-$.
This choice avoids the direct tree-level LEP constraints
associated with the corresponding electron contact
interaction. 
We consider $\Lambda=1$~TeV, $m_{\phi_2}=45$ and 60~GeV,
and set $C_{H11}=C_{H22}=0$. For the collider analysis, we generate dedicated signal
samples and apply the event selection and the previously
trained contact-interaction BDTs described in
Sec.~\ref{sec:analysis}. The purely muonic scenario improves the 3$\sigma$ reach on $C_{H12}$ by approximately 8--13\% across the mass range, primarily due to the higher pre-BDT selection acceptance for muons.

Following the partial-wave unitarity analysis of
Ref.~\cite{Dawson:2025dmi}, and accounting for the two
charge-conjugate mixed-scalar final states, we obtain
\begin{align}
\frac{|C_{\mu\phi12}^{\mu\mu}|}{\Lambda^2}
\leq
\frac{8\pi}{\sqrt{2}\,v\sqrt{s}\,
\lambda^{1/4}
(1,m_{\phi_1}^2/s,m_{\phi_2}^2/s)}.
\label{eq:muon_unitarity}
\end{align}
We consider the bounds evaluated at $\sqrt{s}=0.3$
and 1~TeV.

\begin{figure}
	\centering
    \includegraphics[width=0.8\linewidth]{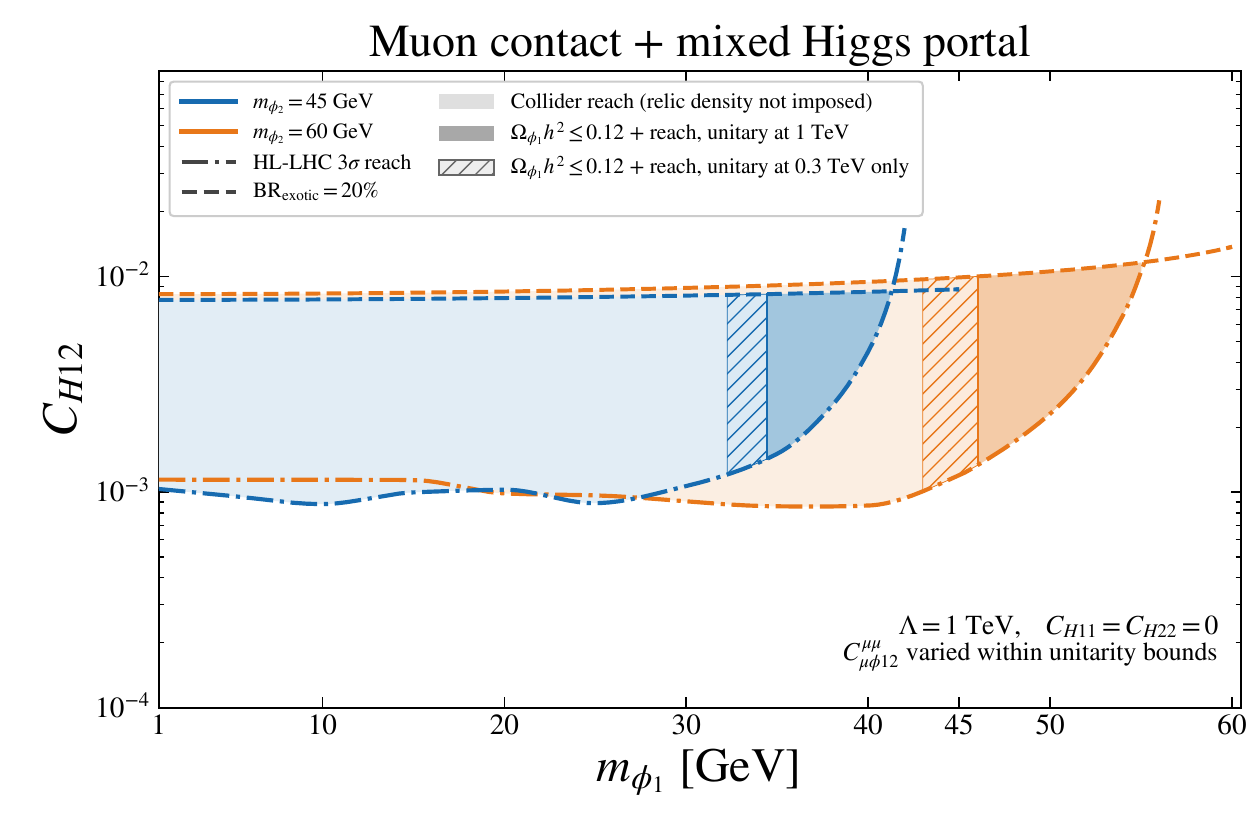}
    \includegraphics[width=0.8\linewidth]{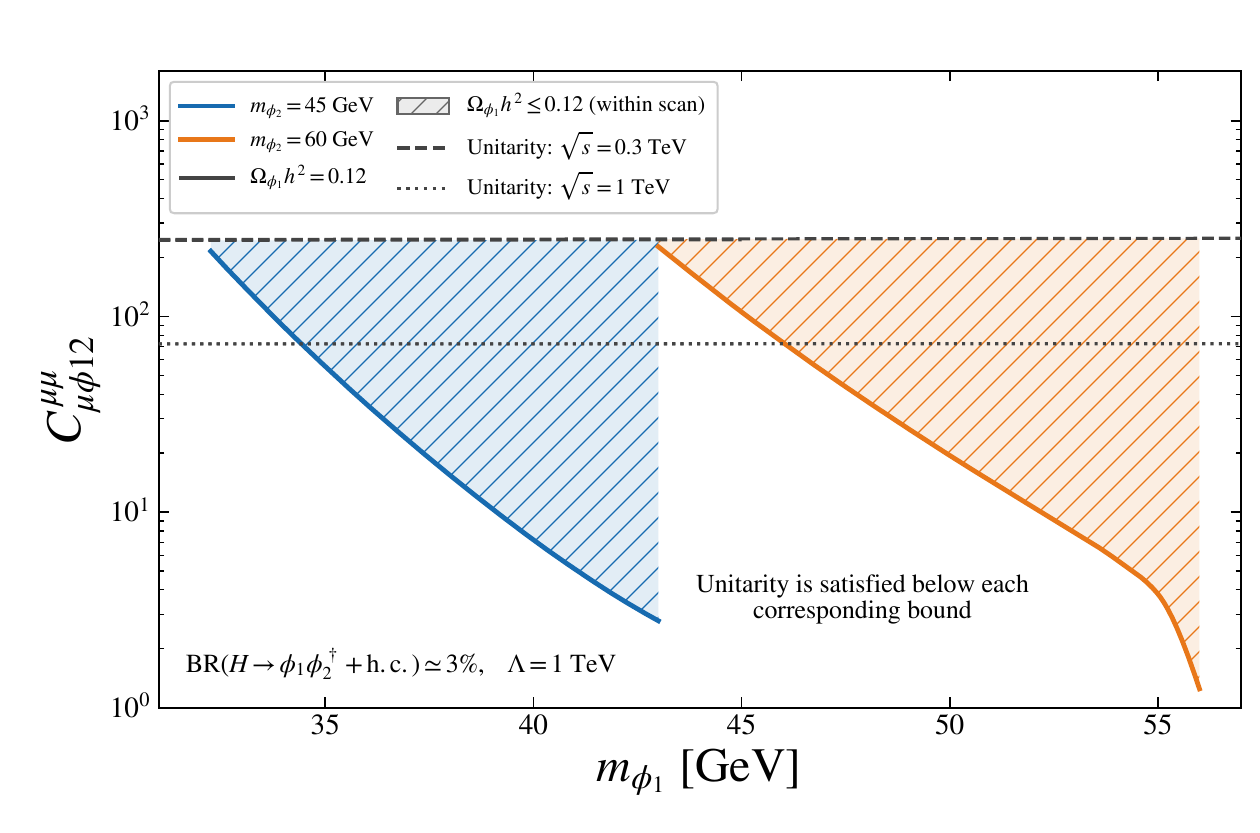}
	\caption{Projected HL-LHC sensitivity and dark matter
relic-density constraints for the muon contact interaction
in conjunction with the mixed Higgs portal, with
$m_{\phi_2}=45$ and 60~GeV, $\Lambda=1$~TeV and
$C_{H11}=C_{H22}=0$.
In the upper panel, the dash-dotted and dashed curves denote
the projected $3\sigma$ collider reach and the reference
upper limit of 20\% on the exotic Higgs branching fraction,
respectively. The lightly shaded regions are accessible to
the collider search below this branching fraction limit.
Varying $C_{\mu\phi12}^{\mu\mu}$, the darker shaded and
hatched regions additionally satisfy
$\Omega_{\phi_1}h^2\leq0.12$ and perturbative unitarity
at $\sqrt{s}=1$~TeV and at 0.3~TeV only, respectively.
The lower panel shows the relic-density contours
$\Omega_{\phi_1}h^2=0.12$ for
${\rm Br}(H\to\phi_{1,2}\phi^\dagger_{2,1})\simeq3\%$.
The shaded regions satisfy the relic-density upper bound
within the scanned parameter range.
The dashed and dotted curves indicate the perturbative
unitarity bounds at $\sqrt{s}=0.3$ and 1~TeV, respectively,
with unitarity satisfied below the corresponding curves.}
	\label{fig:muon_contact}
\end{figure}

In the upper panel of Fig.~\ref{fig:muon_contact}, we
present the projected HL-LHC sensitivity in the
$(m_{\phi_1},C_{H12})$ plane, varying
$C_{\mu\phi12}^{\mu\mu}$ within the corresponding
perturbative unitarity bounds.
As in Figs.~\ref{fig:sensitivity} and
\ref{fig:sensitivity3}, we impose the observed relic
abundance as an upper bound.
In contrast to the narrow region identified in
Fig.~\ref{fig:sensitivity3}, a substantially larger
region satisfying the relic-density constraint can now
be probed through semi-visible Higgs decays.
For a broad range of masses, the observed relic
abundance can be reproduced predominantly through
muon-mediated coannihilation, although both the contact
interaction and the mixed Higgs portal can contribute
significantly near the Higgs resonance.

The lower panel of Fig.~\ref{fig:muon_contact}
illustrates this dependence by showing the values of
$C_{\mu\phi12}^{\mu\mu}$ required to reproduce
$\Omega_{\phi_1}h^2=0.12$ for a representative mixed
Higgs decay branching fraction of approximately 3\%.
For smaller $m_{\phi_1}$, the increasing Boltzmann
suppression of coannihilation requires larger contact
coefficients, which eventually exceed the perturbative
unitarity bounds.
Allowing $\phi_1$ to constitute only a fraction of the
observed dark matter abundance extends the viable
parameter space mainly towards larger $m_{\phi_1}$,
without appreciably lowering the minimum mass allowed
by perturbative unitarity.

Within the simulated collider mass range, the overlap between
the projected HL-LHC sensitivity and the relic-density-allowed
region satisfying perturbative unitarity at $\sqrt{s}=1$~TeV
extends approximately over $m_{\phi_1}=34.4$--41.3~GeV and
46--55~GeV for $m_{\phi_2}=45$ and 60~GeV, respectively, as seen in Table~\ref{tab:thermal_summary}. 
These results demonstrate that semi-visible Higgs searches
can probe a broader class of coannihilation scenarios, even
when interactions other than the Higgs portal predominantly
determine the dark matter relic abundance.

\begin{table}[t]
    \centering
    \small
    \setlength{\tabcolsep}{4pt}
    \renewcommand{\arraystretch}{1.3}
    \begin{tabular}{lllll}
        \hline
        \parbox[t]{0.18\textwidth}{\raggedright
        \textbf{Relic-density mechanism}} &
        \parbox[t]{0.16\textwidth}{\raggedright
        \textbf{Direct detection}} &
        \parbox[t]{0.13\textwidth}{\raggedright
        \textbf{Indirect detection}} &
        \parbox[t]{0.17\textwidth}{\raggedright
        \textbf{LEP constraints}} &
        \parbox[t]{0.25\textwidth}{\raggedright
        \textbf{HL-LHC thermal reach}} \\
        \noalign{\vskip 4pt}
        \hline
        \noalign{\vskip 4pt}

        \parbox[t]{0.18\textwidth}{\raggedright
        Off-diagonal Higgs portal} &
        \parbox[t]{0.16\textwidth}{\raggedright
        Suppressed for small diagonal couplings} &
        \parbox[t]{0.13\textwidth}{\raggedright
        Suppressed} &
        \parbox[t]{0.17\textwidth}{\raggedright
        None: Zh closed, other modes negligible} &
        \parbox[t]{0.25\textwidth}{\raggedright
        $m_{\phi_1}\simeq 54.6$--$54.9$~GeV ($m_{\phi_2}=60$~GeV)} \\
        \noalign{\vskip 4pt}
        \hline
        \noalign{\vskip 4pt}

        \parbox[t]{0.18\textwidth}{\raggedright
        Off-diagonal muon contact interaction} &
        \parbox[t]{0.16\textwidth}{\raggedright
        Suppressed for small diagonal couplings} &
        \parbox[t]{0.13\textwidth}{\raggedright
        Suppressed} &
        \parbox[t]{0.17\textwidth}{\raggedright
        No direct electron-contact constraint} &
        \parbox[t]{0.25\textwidth}{\raggedright
        $m_{\phi_1}\simeq34$--42~GeV\\
        ($m_{\phi_2}=45$~GeV);\\
        46--55~GeV\\
        ($m_{\phi_2}=60$~GeV)} \\
        \hline
    \end{tabular}
    \caption{Comparison of the two coannihilation scenarios
    considered in this work. The thermal reach corresponds
    to the parameter space accessible at the HL-LHC at
    the $3\sigma$ level while satisfying the reference
    upper limit of 20\% on the exotic Higgs branching
    fraction and the relic-density upper bound.
    For the muon-mediated scenario, we require perturbative
    unitarity at $\sqrt{s}=1$~TeV.}
    \label{tab:thermal_summary}
\end{table}

\section{Summary and conclusions}
\label{sec:conclusions}

We have studied semi-visible Higgs decays as a probe of a dark sector with two complex scalars, $\phi_1$ and $\phi_2$, odd under a $\mathbb{Z}_2$ symmetry, within a $\phi$SMEFT framework with operators up to dimension six. The lighter scalar $\phi_1$ is stable and invisible. The heavier scalar $\phi_2$ is produced in $H\to\phi_{1,2}\phi^\dagger_{2,1}$ through the off-diagonal Higgs portal coupling $C_{H12}$, and subsequently decays as $\phi_2\to\phi_1 f\bar f$. We consider two mechanisms for this transition, namely, contact interactions with SM fermions and an effective photon coupling of the type generated at one loop in three-Higgs-doublet models. In the narrow-width approximation, the semi-visible Higgs decay rate is determined by the mixed Higgs portal coupling and the branching fraction of $\phi_2$ into the final state of interest. The transition operator also shapes the dilepton spectrum and therefore the collider acceptance. For the photon-mediated transition, the relic abundance must instead be set by the Higgs resonance or by additional interactions.

Existing data constrain several of the remaining couplings. The diagonal portal $C_{H11}$ is limited by the invisible Higgs width and, more strongly, by direct detection, $|C_{H11}|\lesssim10^{-3}$ for $m_{\phi_1}\simeq50$--60~GeV. The operators built from $(H^\dagger\overleftrightarrow{D}_\mu H)$ are bounded by the invisible and total $Z$ widths, and $C_{DH11}$ is further excluded as an annihilation channel by $Z$-mediated direct detection. Higgs decays into the new scalars are limited by the
bounds on invisible and undetected Higgs decays, which
constrain $C_{H12}$ at the level of a few times $10^{-3}$
away from the kinematic threshold, with weaker constraints
as $m_{\phi_1}+m_{\phi_2}$ approaches $m_H$.

Using the $pp\to ZH$, $Z\to jj$, $H\to\ell^+\ell^-+\MET$ channel and a multivariate analysis based on boosted decision trees, we find that the HL-LHC with an integrated luminosity of $3000~\mathrm{fb}^{-1}$ can reach sensitivities of $C_{H12}\simeq(1.0$--$1.3)\times10^{-3}$ and $(1.5$--$2.2)\times10^{-3}$ for the contact-mediated and photon-mediated transitions, respectively, at the $3\sigma$ level, for the representative heavier-scalar masses considered and assuming prompt $\phi_2$ decays. Over a substantial region of the parameter space, the projected sensitivities reach $C_{H12}$ values well below those constrained by the reference upper limit of 20\% on the exotic Higgs branching fraction. The sensitivity degrades towards mass degeneracy, where the leptons become soft, and as $m_{\phi_1}+m_{\phi_2}$ approaches $m_H$.

Interpreting $\phi_1$ as thermal dark matter, coannihilation through the off-diagonal Higgs portal can reproduce the observed relic abundance without requiring a large diagonal Higgs portal coupling, thereby evading stringent tree-level direct detection constraints on the latter. Reproducing $\Omega_{\phi_1}h^2=0.12$ generally requires values of $C_{H12}$ that are in conflict with the constraints on exotic Higgs decays, except close to the Higgs resonance. For $m_{\phi_2}=60$~GeV and contact-mediated transitions, we find a narrow region around $m_{\phi_1}\simeq54.6$~GeV with $C_{H12}\sim10^{-2}$, where the observed abundance can be reproduced, the considered Higgs-decay constraint is satisfied, and the HL-LHC is sensitive at the $3\sigma$ level. In this region, direct and indirect detection signals are suppressed, making semi-visible Higgs decays a complementary probe of thermal dark matter. The small mass splitting of around $5$~GeV motivates dedicated searches for soft leptons in Higgs decays. A nonzero $C_{H22}$ can reduce the value of $C_{H12}$ required to reproduce the observed abundance, but does not necessarily improve the collider prospects. In contrast, for the photon-mediated transition motivated
by Ref.~\cite{Dey:2023exa}, we find no region among the
benchmarks considered that simultaneously satisfies the
relic-density and exotic Higgs decay constraints and
is accessible at the HL-LHC.

The relic abundance need not, however, be determined
by the mixed Higgs portal itself.
As illustrated by the purely muonic contact interaction,
a substantially larger region of parameter space
becomes accessible through semi-visible Higgs decays
when a separate interaction predominantly determines
the relic abundance through coannihilation.
Requiring perturbative unitarity at $\sqrt{s}=1$~TeV,
we find regions satisfying the relic-density upper bound
and within the projected HL-LHC sensitivity for
$m_{\phi_1}\simeq34$--42~GeV and 46--55~GeV,
for $m_{\phi_2}=45$ and 60~GeV, respectively,
within the simulated collider mass range.

Dedicated searches for soft leptons could extend the
sensitivity towards smaller scalar mass splittings,
while searches for displaced leptons could probe
longer-lived $\phi_2$. Other interesting possibilities
include the hadronic channel $H\to jj+\MET$ and,
for $m_{\phi_2}<m_H/2$, final states with four leptons
and missing transverse energy arising from
$H\to\phi_2\phi_2^\dagger$.

More generally, the semi-visible signature requires
$\phi_1$ to escape the detector and $\phi_2$ to decay
promptly into the final state of interest.
The collider sensitivities presented here therefore
apply independently of the cosmological role of
$\phi_1$, demonstrating the potential of semi-visible
Higgs decays to probe a broader class of dark sectors.

\vspace{3mm}

\acknowledgments
\vspace{-5 mm}
This work is supported by an Australian Research Council Discovery Project. The work of A.R. is supported by the La Caixa Junior Leader fellowship from the ``la Caixa'' Foundation (ID 100010434, fellowship code LCF/BQ/PI24/12040024).
Digital data is available from the authors upon request.

\appendix
\addtocontents{toc}{\protect\hideappendixsubsections}
\section{Constraints on $Z$-current operators}
\label{app:zcurrent}

\subsection{Constraints from invisible Higgs decays}
\begin{figure}
	\centering
    \includegraphics[width=0.49\linewidth]{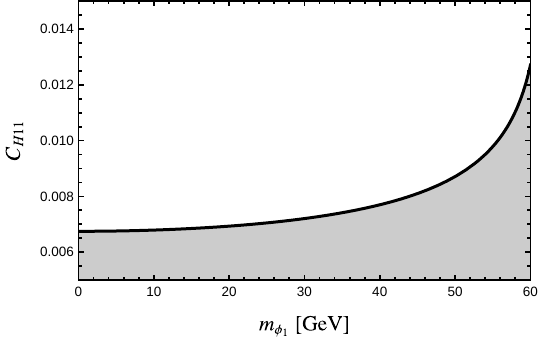}
    \includegraphics[width=0.49\linewidth]{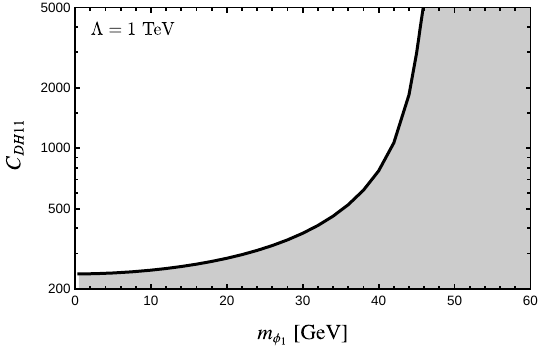}
	\caption{Regions allowed by the invisible Higgs branching
fraction constraint (shaded) for $C_{H11}$ (left panel)
and $C_{DH11}$ (right panel), as functions of $m_{\phi_1}$.
We take $\Lambda=1$~TeV for the dimension-six operator.}
	\label{fig:ch11lim}
\end{figure}

The operator $O_{DH11}$ also contributes to the invisible
Higgs width through the mode
$H\to\phi_1\phi_1^\dagger Z^{(*)}$ followed by
$Z^{(*)}\to\bar\nu\nu$.
The resulting constraint is shown in the right panel
of Fig.~\ref{fig:ch11lim}. It is weaker than the constraint
from the invisible $Z$ width that we show below, in the
mass range where $Z\to\phi_1\phi_1^\dagger$ is kinematically
allowed.

\begin{figure}
	\centering
    \includegraphics[width=0.65\linewidth]{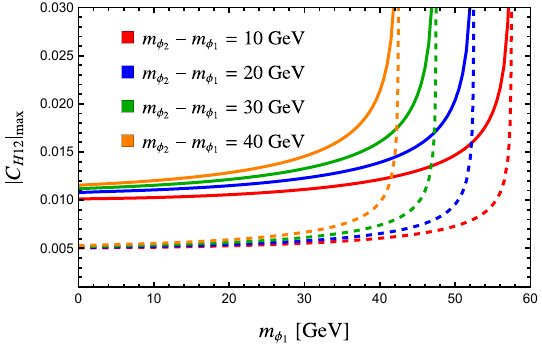}
	 \caption{Upper bounds on $|C_{H12}|$ as a function of
$m_{\phi_1}$ for different mass splittings.
Dashed lines correspond to
${\rm Br}(H\to\phi_{1,2}\phi^\dagger_{2,1})\leq0.1$,
applicable when $\phi_2$ escapes the detector.
Solid lines correspond to
${\rm Br}(H\to\phi_1\phi_1^\dagger\bar\nu\nu)\leq0.1$,
assuming that $\phi_2$ decays within the detector
through $O_{DH12}$.}
	\label{fig:hwidth2}
\end{figure}

Similarly, $O_{DH12}$ can mediate the decay
$\phi_2\to\phi_1\bar\nu\nu$ and thus contribute to the invisible Higgs width in combination with $O_{H12}$. In the narrow width approximation, assuming that $O_{DH12}$ is the only operator mediating the decay of $\phi_2$ and that $\phi_2$ decays within the detector, this only constrains $C_{H12}$. The largest allowed couplings are shown as solid lines in Fig.~\ref{fig:hwidth2}.

Finally, if $\phi_2$ is long-lived and decays outside
the LHC detectors, $H\to\phi_{1,2}\phi^\dagger_{2,1}$
is also limited by the invisible Higgs width, with the
resulting upper bound on $|C_{H12}|$ shown as dashed lines
in Fig.~\ref{fig:hwidth2}.
Here we use
$\Gamma(H\to\phi_{1,2}\phi^\dagger_{2,1})
\equiv\Gamma(H\to\phi_1\phi^\dagger_2)
+\Gamma(H\to\phi_2\phi^\dagger_1)$.

\subsection{Constraints from $Z$ decays}
\label{sec:zdecay}

\subsubsection{Invisible $Z$ width}

These become relevant for the operators with the factor $(H^\dagger \overleftrightarrow{D}^\mu H)$. In this case, $O_{DH11}$ is the same operator as $O_{DH\partial \phi}$ studied in \cite{Dawson:2025dmi}, which was dominantly constrained by the invisible $Z$ width. For $O_{DH11}$ we find
\begin{align}
    \Gamma(Z\to \phi_1\phi_1^\dagger)=\frac{|C_{DH11}|^2}{12\pi }\frac{M_Z^3 v^2}{\Lambda^4}\left(1-\frac{4m_{\phi_1}^2}{m_Z^2}\right)^{3/2}.
\end{align}
Requiring this contribution to the invisible $Z$ width, $\Gamma_{\rm inv}^{\rm new}$,  to be below the difference between the experimental limit and  the SM contribution  ($Z\to \nu{\overline{\nu}}$) at the 95\% confidence level \cite{ALEPH:2005ab},
\begin{align}
  \Gamma_{\rm inv}^{\rm new} \;<\; 2.04 ~\text{MeV} ~~\text{(95$\%$ CL)} 
  \label{eq:z_inv_width}
\end{align}
results in the bound shown on the left panel of Figure~\ref{fig:zwidth}. Where kinematically accessible, this bound is much
stronger than the one from the invisible Higgs width
shown in Fig.~\ref{fig:ch11lim}.

\subsubsection{semi-visible $Z$ decay}

\begin{figure}
	\centering
    \includegraphics[width=0.45\linewidth]{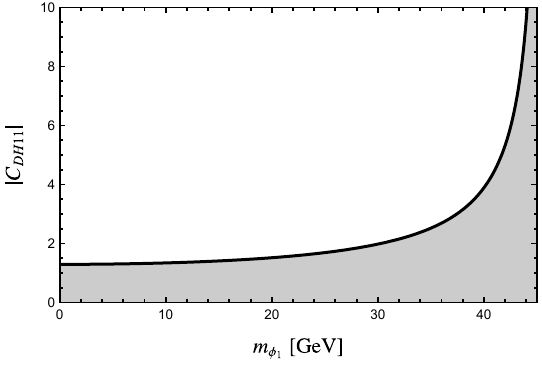}
    \includegraphics[width=0.45\linewidth]{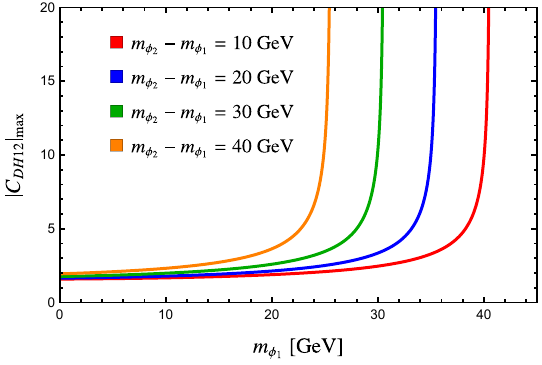}
	\caption{Constraints on the $Z$-portal couplings
for $\Lambda=1$~TeV.
Left panel: the shaded region is allowed by the
invisible $Z$ width at 95\% CL.
Right panel: upper bounds on $|C_{DH12}|$ from
the total $Z$ width at 95\% CL for different
scalar mass splittings.}
	\label{fig:zwidth}
\end{figure}

The more interesting operator in this case is then $O_{DH12}$ which  also contributes to the semi-visible $Z$ decay $Z\to \bar f f+ \MET$. This operator generates $Z\to \phi_{1,2}^\dagger\phi_{2,1}$ and it can also mediate the transition $\phi_2\to\phi_1\bar f_if_i$ through an intermediate $Z$ boson. In the narrow width approximation, 
\begin{align}
    \Gamma(Z\to \phi_1\phi_1^\dagger \bar f f)=\frac{|C_{DH12}|^2}{6\pi }\frac{M_Z^3 v^2}{\Lambda^4}\lambda(1,\frac{m_{\phi_1}^2}{M_Z^2},\frac{m_{\phi_2}^2}{M_Z^2})^{3/2}{\rm Br}(\phi_2\to\phi_1 \bar f f).
\end{align}
To our knowledge, there is no dedicated search for semi-visible $Z$ decay modes, but we can place a conservative constraint by comparing the measured $Z$ width \cite{ParticleDataGroup:2026mpi} with its SM value\footnote{Taken from the review by  J. de Blas,  S. Dittmaier and R. Kogler, "Electroweak Model and Constraints on New Physics" in the PDG \cite{ParticleDataGroup:2026mpi}.}
\begin{align}
    (\Gamma_Z)_{\rm exp}&=2.4955\pm 0.0023 {\rm ~GeV}\\
     (\Gamma_Z)_{\rm SM}&=2.4942\pm 0.0005  {\rm ~GeV}.
\end{align}
These two numbers imply a one-sided 95\% CL upper
bound on additional contributions to the total
$Z$ decay width, given by
$\Gamma_{\rm unobs}\leq0.0052$~GeV.
Applying this bound to the sum of the mixed-scalar
decay channels
$Z\to\phi_{1,2}\phi^\dagger_{2,1}$ results in the
constraints shown in the right panel of
Fig.~\ref{fig:zwidth} for $\Lambda=1$~TeV.

\subsection{$Z$-mediated dark scalar decays}
For the operator  $O_{DH12}$, the invisible decay of $\phi_2$ into neutrino pairs proceeds through an intermediate $Z$ boson and results in the decay rate,
\begin{align}
\Gamma(\phi_2\to\phi_1\nu\bar\nu)
 = \frac{C_{DH12}^2\, m_Z^2\, m_{\phi_2}^3}{64\pi^3\Lambda^4}\; F(r_1,r_Z),
 \label{eq:phi2decayD}
\end{align}
\begin{align}
F(r_1,r_Z) ={}& \left(1-r_1^2\right)\left[\,9\left(1+r_1^2\right) r_Z^2 - 2\left(1-r_1^2\right)^2 - 6\, r_Z^4\right] \nonumber\\
 &+ 6\, r_Z^2 \Big[\left(r_Z^2-r_1^2-1\right)\left\{\mathcal{G}\!\left(1+r_Z^2-r_1^2\right)-\mathcal{G}\!\left(r_1^2+r_Z^2-1\right)\right\}
   - \left(\lambda_Z + 2 r_1^2\right)\ln r_1 \Big],
\end{align}
\begin{align}
\mathcal{G}(x) \equiv \sqrt{\lambda_Z}\;\operatorname{artanh}\!\frac{x}{\sqrt{\lambda_Z}}
=\begin{cases}
\dfrac{\sqrt{\lambda_Z}}{2}\,\ln\left|\dfrac{x+\sqrt{\lambda_Z}}{x-\sqrt{\lambda_Z}}\right|, & \lambda_Z>0 \quad (m_{\phi_1}+m_{\phi_2}<m_Z),\\[2.5ex]
\sqrt{-\lambda_Z}\;\arctan\!\dfrac{x}{\sqrt{-\lambda_Z}}, & \lambda_Z<0 \quad (m_{\phi_1}+m_{\phi_2}>m_Z).
\end{cases}
\end{align}
with $r_Z=m_Z/m_{\phi_2}$ and $\lambda_Z=\lambda(1,r_1^2,r_Z^2)$.  The invisible Higgs decay through $C_{H12}$ and the channel of Eq.~\ref{eq:phi2decayD} leads to the limit shown as a solid line in Figure~\ref{fig:hwidth2}. More complicated forms arise for massive fermions, which we treat numerically. 
\begin{figure}
    \centering
    \includegraphics[width=0.43\linewidth]{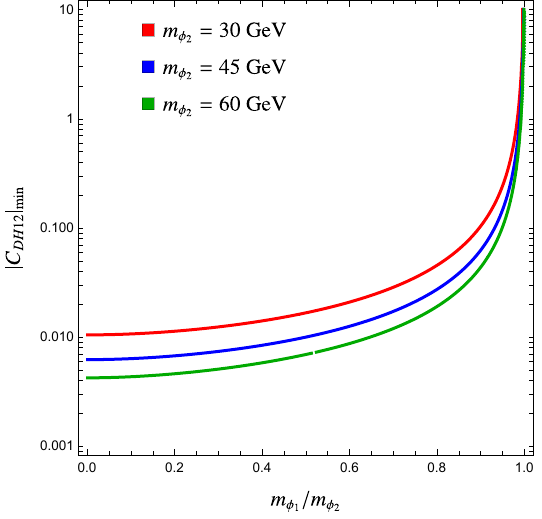}
    \caption{Lower limits on $|C_{DH12}|$ below which the
    $\phi_2$ proper decay length exceeds 5~m.
    The apparent discontinuity on the green line occurs at
    $m_{\phi_1}+m_{\phi_2}=m_Z$.
    We take $\Lambda=1$~TeV.}
    \label{fig:visibleLHC_Z}
\end{figure}

\section{Photon mediation amplitudes}
\label{app:photon}

When a photon is responsible for the $\phi_2\to\phi_1 \ell^+\ell^-$ transition, as via the operator ${O}_{\phi\phi A}$ the overall gauge invariant amplitude for the process $H(k)\to \phi_1(p_1)\phi_1^\dagger(p_2)\gamma^*(q)$ takes the form
\begin{align}
\label{eq:gaugeinvamp}
    M_\mu =& \frac{1}{m_H^3}\left(A(x_1)(x_1q^\mu-q^2p_1^\mu)-A(x_2)(x_2q^\mu-q^2p_2^\mu)\right)\\
    +&\frac{B(x_i)}{m_H^3}\left(x_2p_{1\mu}-x_1p_{2\mu}\right)+\frac{C(x_i)}{m_H^3}\epsilon_{\mu\nu\alpha\beta}p_1^\nu p_2^\alpha q^\beta
\end{align}
in which the kinematic invariants are $x_i=q\cdot p_i$, and $A,B$ are form factors that may arise through loops containing charged particles as in the model of \cite{Dey:2023exa}. For invisible particles represented by complex scalar fields, as appropriate for particles with dark charges, the leading terms in these amplitudes can be encoded via the dimension-eight effective Lagrangian of the form
\begin{align}
    {\cal L}&=i\frac{e}{\Lambda^4}(H^\dagger H) \left[C_{H\phi\phi A} \partial^\mu F_{\mu\nu}\left(\phi^\dagger\partial^\nu\phi-\phi\partial^\nu\phi^\dagger\right)\right. \\
    &+\left.
    C_{H\phi\phi B}~F^{\mu\nu}\partial_\mu\phi\partial_\nu\phi^\dagger+C_{H\phi\phi C}~\tilde F^{\mu\nu}\partial_\mu\phi\partial_\nu\phi^\dagger\right]
\end{align}
which results in 
\begin{align}
    A(x_i)= e^2\frac{vm_H^3}{\Lambda^4}~ C_{H\phi\phi A},\hfill \quad  B(x_i)= e^2\frac{vm_H^3}{\Lambda^4}~ C_{H\phi\phi B},\hfill \quad C(x_i)=e^2\frac{vm_H^3}{\Lambda^4}~ C_{H\phi\phi C}
\end{align}
At dimension eight, this would typically result in amplitudes that are too small to be observable. Here, the coannihilation hypothesis plays an important role, as the amplitude can also be generated in combination with the Higgs portal  $O_{H12}$ through the decay chain
\begin{align}
    H \to\phi_1 \phi_2^\dagger + \phi_2 \phi_1^\dagger \to \phi_1\phi_1^\dagger \gamma^* \to \phi_1\phi_1^\dagger\ell^+\ell^-.
    \label{eq:hdecaygammachain}
\end{align}
This path results in an $A$ form factor suppressed only by $\Lambda^2$,
\begin{align}
    A(x_i)&=C_{H12}C_{\phi\phi A} e\frac{vm_H^3}{\Lambda^2}\frac{1}{(q^2+2x_i+m_{\phi_1}^2)-m_{\phi_2}^2+im_{\phi_2}\Gamma_{\phi_2}}
\end{align}
The narrow width approximation further eliminates this suppression as the factor $C_{\phi\phi A}/\Lambda^2$ also occurs in the total $\phi_2$ width. The net result is that this process only probes $C_{H12}$, although the photon-mediation dictates the shape of the decay spectrum.

As the new scalars $\phi_{1,2}$ are electrically neutral, gauge invariance requires the transition $\phi_2(k)\to \phi_1(p)\gamma^*(q)$  to proceed via an amplitude of the form 
\begin{align}
     M \sim \frac{1}{m_H^2}\left(k_\mu p_{\nu}-k_\nu p_{\mu}\right)F^{\mu\nu},
\end{align}
which, at lowest dimensionality, is generated by ${O}_{\phi\phi A}$ and arises from loops that include charged particles in UV completions. 

\section{Parton-level dilepton spectra}
\label{app:spectra}
\begin{figure}
	\centering
    \includegraphics[width=0.49\linewidth]{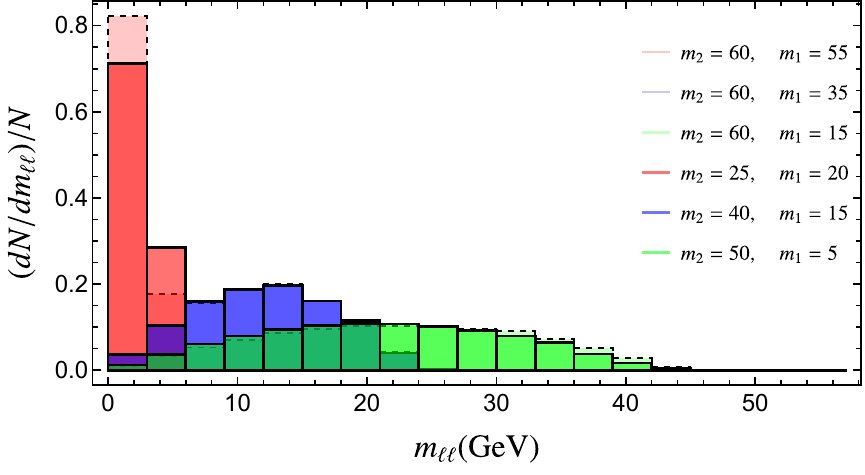}
     \includegraphics[width=0.49\linewidth]{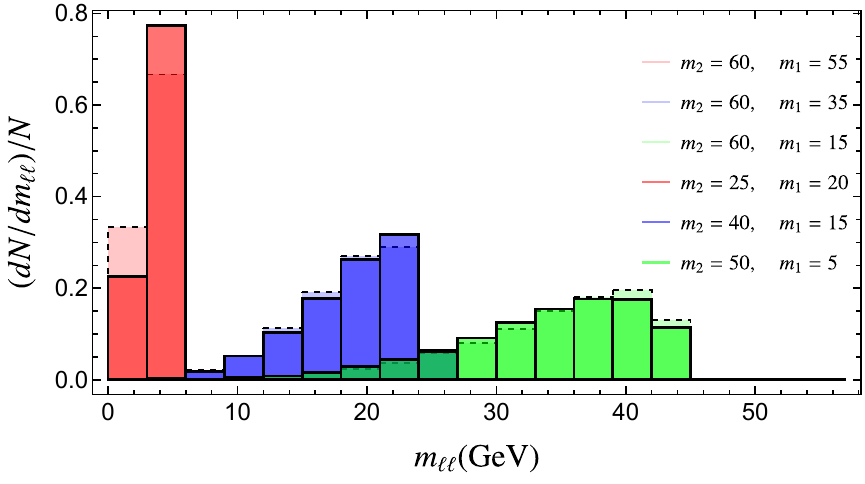}
	\caption{Normalised $m_{\ell\ell}$ distributions for
$pp\to ZH\to jj\phi_1\phi_1^\dagger\ell^+\ell^-$
at the {\tt MadGraph5} level, for photon-mediated
(left) and contact-term-mediated (right)
$\phi_2$ decays.}
	\label{fig:mad-dist}
\end{figure}

The normalised $m_{\ell\ell}$ distributions in
$pp\to ZH$ with $Z\to jj$ and
$H\to\phi_1\phi_1^\dagger\ell^+\ell^-$,
including both muons and electrons, are shown at
the {\tt MadGraph5} level in Fig.~\ref{fig:mad-dist}.
The left panel corresponds to the photon-mediated
decay, Eq.~\ref{eq:emver}, and the right panel to
the decay mediated by the contact terms in
Eq.~\ref{eq:llyukawa}.

The figure shows how the spectra differ when
the $\phi_2$ decay is mediated by two different
operators. At this level, the signal distributions
depend mostly on the mass difference
$m_{\phi_2}-m_{\phi_1}$, rather than on the individual
scalar masses, as illustrated by pairs of mass
benchmarks with the same mass splitting.
These differences in the spectra play a role in
the separation of signal from background, resulting
in different LHC sensitivities for the two
interactions.

\bibliographystyle{JHEP.bst}
\bibliography{ref.bib}
\end{document}